\documentclass[11pt,a4paper]{article}

\usepackage[T1]{fontenc}
\usepackage[utf8]{inputenc}
\usepackage{lmodern}
\usepackage{microtype}
\usepackage[margin=20mm]{geometry}
\usepackage{amsmath,amssymb}
\usepackage{graphicx,array,booktabs,longtable}
\usepackage[font=small,labelfont=bf]{caption}
\usepackage{placeins}
\usepackage[round]{natbib}
\usepackage{xcolor}
\usepackage[colorlinks=true,allcolors=blue!55!black]{hyperref}

\graphicspath{{figures/}}
\newcommand{\doi}[1]{doi: \href{https://doi.org/#1}{\nolinkurl{#1}}}
\newcommand{\arxiv}[1]{\href{https://arxiv.org/abs/#1}{arXiv:#1}}
\newcommand{\msun}{\ensuremath{{\rm M}_{\odot}}}
\newcommand{\mbh}{\ensuremath{M_{\rm BH}}}
\newcommand{\mstar}{\ensuremath{M_{\star}}}
\newcommand{\lmbh}{\ensuremath{\log(\mbh/\msun)}}
\newcommand{\kms}{\ensuremath{\,{\rm km\,s^{-1}}}}
\newcommand{\ha}{H\,$\alpha$}
\newcommand{\nii}{[N\,\textsc{ii}]}
\newcommand{\sii}{[S\,\textsc{ii}]}
\newcommand{\oiii}{[O\,\textsc{iii}]}
\hypersetup{
  pdftitle={Broad H-alpha persistence reveals contamination at the low-mass end of the DESI black hole census},
  pdfauthor={Subhadeep Dutta and Sabyasachi Pal}}

\title{\Large\bfseries Broad H\,$\boldsymbol{\alpha}$ persistence reveals contamination at the\\
low-mass end of the DESI black hole census}
\author{Subhadeep Dutta\thanks{E-mail: \href{mailto:dutta.s.mcc@gmail.com}{dutta.s.mcc@gmail.com}}
\quad and\quad
Sabyasachi Pal\thanks{Corresponding author. E-mail: \href{mailto:sabya.pal@gmail.com}{sabya.pal@gmail.com}; ORCID: \href{https://orcid.org/0000-0003-2325-8509}{0000-0003-2325-8509}}\\[8pt]
\normalsize Department of Pure and Applied Sciences, Midnapore City College,\\
\normalsize Kuturia, Bhadutala, Paschim Medinipur, West Bengal 721129, India}
\date{}

\begin{document}
\abovedisplayshortskip=6pt plus 3pt

\maketitle

\begin{abstract}
Black hole masses below $10^{6}$\,\msun\ in the first data release of the Dark Energy
Spectroscopic Instrument (DESI) are based on a weak broad \ha\ line in one spectrum. We have
studied the persistence of the broad line in 424 galaxies of this census using Sloan Digital Sky
Survey spectra taken typically 16\,yr earlier. The spectra were fitted in two tests which treat
ionized outflows differently, and the sensitivity was estimated using simulated lines. Below
$10^{6}$\,\msun, the two tests detect a broad line at both dates in 34 and 33 of 118 galaxies,
but 44 and 58 are expected if all lines are real and constant. Only 24 of 39 low-mass lines
which the first test should easily find in DESI are detected, but 205 of 210 above
$10^{6.5}$\,\msun. The fraction of real lines is estimated to be 75 per cent (95 per cent
interval 65--83) below $10^{6.5}$\,\msun, or lower if false detections are frequent, and 99 per
cent above. The low-mass end is contaminated, most probably by outflows. Only 14 of the 118 pass
both tests at both dates, and their line widths are typically 1.6 times the published ones.

\medskip
\noindent\textbf{Keywords:}
galaxies: active; galaxies: dwarf; galaxies: nuclei; quasars: emission lines; quasars:
supermassive black holes; techniques: spectroscopic
\end{abstract}

\section{Introduction}
\label{sec:intro}

The number of black holes below $10^{6}$\,\msun\ in nearby galaxies can be used to study the
formation of the first massive black holes \citep{greene20}. Most of these black holes are known
only as active galactic nuclei (AGN), and their masses are estimated using the width and the
luminosity of a broad \ha\ line in one optical spectrum \citep{gh07,reines13}. The number of
such objects has increased considerably with the Dark Energy Spectroscopic Instrument
\citep[DESI;][]{desiinst}. Using its first data release \citep[DR1;][]{desidr1}, \citet{pucha26}
have identified 17\,949 broad-line AGN, which include 792 black holes below $10^{6}$\,\msun\ and
50 below $10^{5}$\,\msun.

For a low-mass black hole, the broad line is weak and only a few times wider than the narrow
lines, and it can be confused with other features. Ionized outflows produce wings on all the
lines, and they have been found in 1502 dwarf galaxies with an AGN in DESI \citep{rodriguez26}.
Supernovae also produce a broad \ha\ line, which fades with time. Earlier, \citet{baldassare16}
observed 16 dwarf galaxies again after 5--14\,yr. The broad line had faded or was ambiguous in
all 14 galaxies with narrow-line ratios of star formation, but it was persistent in the two
galaxies with AGN ratios. \citet{pucha26} recommended caution for widths below 1000\kms\ and
studied such objects using stacked spectra and, where the stacks were not conclusive, visual
inspection. Missed outflows were found in 221 of the 299 inspected galaxies. The 50 DESI objects
below $10^{5}$\,\msun\ were fitted again by \citet{guo26}, who retained four of them. To our
knowledge, the contamination which remains in the census has not been measured as a function of
black hole mass.

Many DESI galaxies were observed years earlier during the Sloan Digital Sky Survey
\citep[SDSS;][]{york00}. A broad line from the gas close to a black hole should normally be
present in both spectra, and its persistence over $\sim$15\,yr has been used as evidence for an
AGN \citep{burke21}. However, a few AGN are known to change their type \citep{ricci23}. A
supernova, or a feature due to noise or the fitting procedure, is much less likely to be present
twice. An outflow is also persistent, and it has to be identified using the other lines. In this
paper, we have fitted the DESI and SDSS spectra of 424 galaxies of this census using the same
procedure. We have estimated the fraction of galaxies with a broad line at both dates as a
function of the published black hole mass and compared it with the fraction expected from the
sensitivity of the fits. We have also estimated the fraction of real lines and compared the line
properties as indicators of reliability.

\section{Data and sample}
\label{sec:data}

We have used the public version \citep{puchadata} of the catalogue of \citet{pucha26}. Of its
17\,949 entries, 17\,788 are classified as confident (flag 0). For each galaxy, we have used the
spectrum with the highest signal-to-noise ratio (S/N) of the broad line, which leaves 17\,679
galaxies, including 636 with \mbox{$\lmbh\leq6$}. We have then selected the lines with a full
width at half-maximum (FWHM) of at least 700\kms, which is also the lower limit of our main
test. At low mass, 486 of the 636 galaxies fulfil this condition, and the other 150 remain
untested. In this paper, \mbh\ is always the published mass. It was estimated from the broad
line itself and has no meaning if this line is not real. The stellar masses in the catalogue are
those of \citet{siudek24}.

The spectra were obtained from the SPARCL service \citep{sparcl}. The older spectrum was taken
from SDSS DR17 \citep{sdss17}, within 1\,arcsec of the DESI position and at least 1\,yr before
the DESI spectrum in the rest frame. If several were available, we have used the one with the
highest S/N near \ha.

The sample consists of the galaxies with an older spectrum in three groups: all 63 galaxies with
$\mstar\leq10^{9.5}$\,\msun\ (hereafter dwarfs); all 97 galaxies with higher stellar mass and
$\lmbh\leq6$; and 264 galaxies with higher stellar mass and $\lmbh>6$. The last group was
obtained from random draws of 300 galaxies in each of four mass bins (6--6.5, 6.5--7, 7--7.5 and
$>$7.5), of which 72, 48, 63 and 81 have an older spectrum, respectively. The redshifts are
0.008--0.447. The older spectra (344 from the SDSS and 75 from the BOSS spectrograph;
\citealt{boss}) were taken 1.3--21.2\,yr earlier in the rest frame (median 15.7\,yr). For five
galaxies, all above $10^{6}$\,\msun, the older spectrum is not usable at \ha, and they are left
out when both dates are compared.

Four comparison groups, with no galaxy in common with the sample, were analysed using the same
procedure: 30 starburst galaxies without a catalogued broad line; 54 AGN in massive galaxies
($\mstar>10^{10}$\,\msun), matched to the dwarfs in redshift, broad-line S/N, width and
narrow-line class; 59 AGN or composite dwarfs without a published broad line; and 42 dwarfs with
narrow-line ratios of star formation, a class not included in the catalogue, and with a broad
\ha\ line of at least 1000\kms\ in the EmFit measurements of DR1.

\begin{figure}[htbp]
\centering
\includegraphics[width=\textwidth]{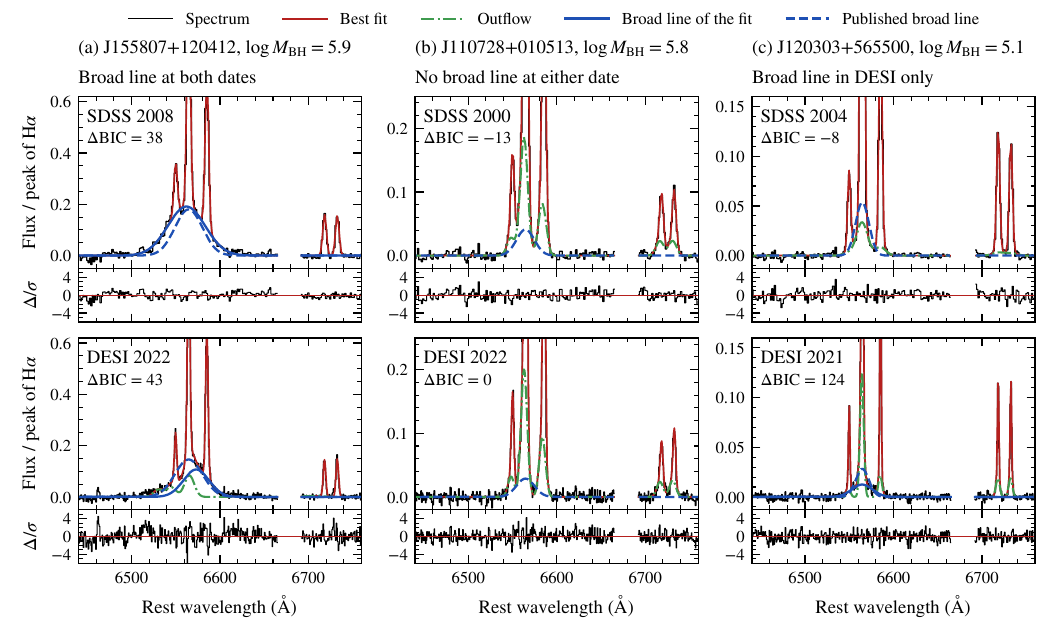}
\caption{Examples of the \ha\ region in the older SDSS spectrum (upper row) and in the DESI
spectrum (lower row) for three galaxies with published masses below $10^{6}$\,\msun. The stellar
continuum has been subtracted. The black line is the spectrum, the red line the best fit of the
forbidden-line test, the green dash-dotted line its outflow component and the blue solid line
its broad \ha\ line, if the test finds one. The blue dashed line is the broad line as published,
with its width and its flux ratio to the narrow line. $\Delta$BIC is the evidence for a broad
line, which has to be at least 10. The small panels show the residuals in units of the error.
(a) A broad line is found at both dates. (b) No broad line is found at either date. (c) A broad
line is found in the DESI spectrum but not in the SDSS spectrum; it is weaker than the limit of
the main test. The fluxes are divided by the peak of the fitted \ha\ line. The peaks of the
strong lines lie outside the plotted range, and the vertical ranges differ.}
\label{fig:examples}
\end{figure}

\section{Method}
\label{sec:method}

\subsection{Two tests for a broad line}
\label{sec:main}

For the main test, the stellar continuum was fitted using \textsc{ppxf} \citep{ppxf} with the
E-MILES models \citep{emiles} and was subtracted. We first fitted the \oiii\ doublet. If a
second, blueshifted or broader component was needed, a component with the same velocity and
width was added to \ha, \nii\ and \sii. The \ha\ region (6430--6800\,\AA) was then fitted with
and without one broad Gaussian line. The narrow lines share one velocity and one width. The
errors were increased by the same factor for both models when the reduced $\chi^2$ was above
unity. A broad line is detected if (i) the Bayesian information criterion (BIC) decreases by at
least 10; (ii) the FWHM is 700--9900\kms; (iii) the S/N of the broad line is at least 5; and
(iv) its flux is at least 0.20 of the narrow \ha\ flux. Further details of both tests are given
in Appendices~\ref{sec:s1} and \ref{sec:s2}.

The result of the main test may depend on the treatment of the outflow, and we have also used
the forbidden-line test, in which the outflow is not fixed by \oiii. An outflow is observed in
\ha, \nii\ and \sii, but the dense gas near a black hole does not emit forbidden lines. We have
compared four models: narrow lines only (N); narrow lines and a broad \ha\ line (B); narrow
lines and an outflow of free velocity and width in all lines, with forbidden-to-\ha\ ratios of
at least 0.7 of those of the narrow component (O); and both (BO). A broad line is detected if
the better of B and BO has a BIC lower by at least 10 than the better of N and O, with an FWHM
of at least 500\kms. Otherwise, it is rejected if N or O is preferred over B by at least 10, and
inconclusive in the other cases. A galaxy is counted as detected at both dates only if both
spectra have a broad line. For the two spectra together, we call a galaxy confirmed if the DESI
spectrum has a broad line and the older one does not contradict it, and rejected if the DESI
spectrum has none and the older one does not show it either. The criteria of each test were
fixed before it was run.

\subsection{Sensitivity and fraction of real lines}
\label{sec:real}

A real but weak line can be missed. To estimate this effect, we have added the published broad
line of each galaxy to the narrow-line model of its own DESI and SDSS spectrum and repeated the
tests for 100 realizations of the noise (10--30 for the slower forbidden-line test). The flux
and the width of the added line were varied at random by the same factors in both spectra, with
standard deviations of 0.17 and 0.07\,dex. This is the scatter between our values and the
published ones at $10^{6}$--$10^{6.5}$\,\msun, where the lines are weak but mostly detected. The
mean fraction of recoveries in the main test is 0.56 in the DESI and 0.43 in the SDSS spectra
for $\lmbh\leq6$, and 0.98 and 0.92 above 6.5. If all the lines are real and constant, the
expected number of detections at both dates is the sum of the fractions of realizations with a
detection in both spectra.

If only a fraction $f$ of the published lines is real, the probability of detecting a line in
galaxy $i$ is
\begin{equation}
P_i = f\,s_i + (1-f)\,a ,
\label{eq:real}
\end{equation}
where $s_i$ is the fraction of recoveries and $a$ is the probability of a false detection. We
have used $a=0.05$, which is consistent with the starburst galaxies (Section~\ref{sec:checks}),
and estimated $f$ from the DESI detections using maximum likelihood; other values of $a$ are
discussed in Section~\ref{sec:limits}. For the forbidden-line test, the lower limits of the main
test on the width (700\kms) and on the flux ratio (0.20) were also applied. All the intervals
are at 95 per cent: credible intervals with a uniform prior for $f$, and Wilson intervals for
the observed fractions.

\begin{table}[htbp]
\centering
\caption{Percentage of galaxies with a broad \ha\ line in the DESI spectrum and at both dates,
and the estimated percentage of real lines for $a=0.05$. The 95 per cent intervals are given in
parentheses. $N$ is the number of galaxies, and $N_2$ is the number of those with a usable older
spectrum, to which the columns `Both dates' refer. The columns `Expected' give the percentage
for the test on their left if all the lines are real and constant. The lower part lists the
comparison groups.}
\label{tab:results}
\scriptsize
\setlength{\tabcolsep}{2.5pt}
\begin{tabular}{lcccccccccc}
\toprule
Group & $N$ & \multicolumn{2}{c}{DESI spectrum} & $N_2$ & \multicolumn{4}{c}{Both dates} & \multicolumn{2}{c}{Real lines} \\
 & & Main & Forbidden & & Main & Expected & Forbidden & Expected & Main & Forbidden \\
\midrule
$\lmbh\leq6$ & 118 & 44 (35--53) & 65 (56--73) & 118 & 29 (21--38) & 38 & 28 (21--37) & 49 & 73 (59--86) & 72 (56--85) \\
6--6.5 & 88 & 65 (54--74) & 60 (50--70) & 87 & 52 (41--62) & 70 & 37 (27--47) & 61 & 75 (63--85) & 67 (53--79) \\
$>$6.5 & 218 & 96 (92--98) & 95 (92--97) & 214 & 86 (80--90) & 91 & 84 (79--88) & 82 & 99 (96--100) & 99 (96--100) \\
\addlinespace[6pt]
Starbursts & 30 & 7 (2--21) & 27 (14--44) & 28 & 4 (1--18) & -- & 4 (1--18) & -- & -- & -- \\
Matched massive AGN & 54 & 87 (76--94) & 81 (69--90) & 52 & 75 (62--85) & -- & 50 (37--63) & -- & -- & -- \\
No published broad line & 59 & 31 (20--43) & 46 (34--58) & 59 & 22 (13--34) & -- & 24 (15--36) & -- & -- & -- \\
Star-forming ratios & 42 & 38 (25--53) & 76 (61--87) & 39 & 21 (11--36) & -- & 31 (19--46) & -- & -- & -- \\
\bottomrule
\end{tabular}
\end{table}

\section{Results}
\label{sec:results}

\subsection{Dependence on the published mass}
\label{sec:mass}

\begin{figure}[htbp]
\centering
\includegraphics[width=0.62\textwidth]{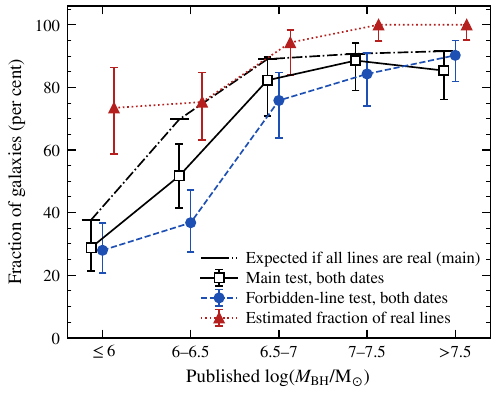}
\caption{Percentage of galaxies with a broad \ha\ line at both dates in the main test (black
open squares, solid line) and in the forbidden-line test (blue circles, dashed line), and the
estimated percentage of real lines from the main test (red triangles, dotted line), as a
function of the published black hole mass. The black dash-dotted line shows the percentage that
is expected in the main test if all the lines are real and constant. The error bars are 95 per
cent intervals. The bins contain 118, 88, 62, 71 and 85 galaxies, of which 118, 87, 62, 70 and
82 have a usable older spectrum.}
\label{fig:mass}
\end{figure}

Three examples are shown in Fig.~\ref{fig:examples}. The results are listed in
Table~\ref{tab:results}, and their variation with the published mass is shown in
Fig.~\ref{fig:mass}. The first entries of the complete list are given in Table~\ref{tab:sample}.
In the main test, a broad line is detected at both dates in 34 of the 118 galaxies with
$\lmbh\leq6$, compared with 183 of 214 above 6.5. A large part of this difference is due to the
sensitivity, as a low published mass implies a weak line. If all the lines were real and
constant, we would expect $44\pm4$ detections at low mass ($p=6\times10^{-3}$ for 34 or fewer)
and $194\pm3$ at high mass. The loss of 6 per cent at high mass shows the combined effect of
variable lines, of the different instruments and of the imperfect model. The loss is 23 per cent
at low mass and 26 per cent between 6 and 6.5 (45 detections, 61 expected). It is already
observed in the DESI spectra, from which the lines were published. In these spectra, 52 lines
are detected at low mass, compared with $66\pm4$ expected ($p=8\times10^{-4}$), and 57 lines
between 6 and 6.5, compared with $74\pm2$ expected. Above 6.5, the numbers are in agreement (209
and $212\pm2$).

The contamination is also observed without any correction, if we use only the lines which should
easily be found, i.e. in at least 80 per cent of the simulated DESI spectra. At low mass, the
main test detects only 24 of 39 such lines (62 per cent, 46--75), compared with 35 expected. The
numbers are 50 of 67 between 6 and 6.5 and 205 of 210 above 6.5. In 13 of the 15 low-mass
galaxies without a detection, an additional broad component still improves the fit (criterion
i), but fails other criteria (width: 8, flux ratio: 8, S/N: 3) and has typically only 39 per
cent of the published flux. The published line is not confirmed by this test, but a weaker line
cannot be excluded. The forbidden-line test, with the limits of Section~\ref{sec:real}, detects
a similar fraction of such lines (19 of 29), but finds a broad line in 8 of the 15 galaxies. The
fraction of real lines is estimated to be 73 (59--86), 75 (63--85) and 99 (96--100) per cent in
the three mass ranges, and 75 (65--83) per cent for the two lower ones together, which implies
that the contamination extends above $10^{6}$\,\msun.

A similar dependence on the mass is observed at redshifts below 0.15, among the galaxies which
SDSS had targeted as ordinary galaxies and not because of a broad line (both in
Appendix~\ref{sec:s7}), and in the 361 galaxies outside the dwarf sample (28 of 97 and 159 of
188 at both dates; Fisher's exact test, $p=10^{-20}$).

The forbidden-line test shows the same trend. A broad line is detected at both dates in 33 of
118 galaxies at low mass (58 expected) and in 180 of 214 at high mass (175 expected). It rejects
28 of the 118 low-mass lines (24 per cent, 17--32), but only four above 6.5.

The two tests give similar fractions at low mass, but they often select different galaxies. For
$\lmbh\leq6$, only 14 galaxies pass both of them at both dates, and 53 pass at least one. Above
6.5, the numbers are 166 and 197. The main reason is the treatment of the outflow. In the DESI
spectra of the 65 low-mass galaxies with an outflow in \oiii, the main test detects 18 lines,
compared with 34 in the other 53 galaxies. The forbidden-line test, with the limits of
Section~\ref{sec:real}, detects 36 and 18, respectively. The main test can assign a part of a
broad \ha\ line to the \oiii\ outflow. It can also mistake an outflow which is not seen in
\oiii\ for a broad line. In 61 low-mass galaxies, the two tests contradict each other in the
DESI spectrum. The models of the forbidden-line test describe 49 of these spectra better (BIC
lower by at least 10), and those of the main test only two; examples are shown in
Appendix~\ref{sec:s6}. For an individual low-mass object, a single test is not sufficient.

\begin{table}[htbp]
\centering
\caption{Results for the individual galaxies: name, redshift, published stellar and black hole
masses, published FWHM and flux ratio (broad to narrow) of the \ha\ line, time between the two
spectra in the rest frame, and results of the two tests for the DESI and the SDSS spectrum (Y:
broad line; N: no broad line; I: inconclusive). Only the first five entries are shown. All 424
galaxies are listed in Table~\ref{tab:all}.}
\label{tab:sample}
\footnotesize
\begin{tabular}{lcccccccccc}
\toprule
Name & $z$ & $\log\mstar$ & $\log\mbh$ & FWHM & Ratio & $\Delta t$ & \multicolumn{2}{c}{Main test} & \multicolumn{2}{c}{Forbidden-line test} \\
(J2000) & & (\msun) & (\msun) & (km\,s$^{-1}$) & & (yr) & DESI & SDSS & DESI & SDSS \\
\midrule
J000451+000840 & 0.1869 & 10.23 & 6.45 & 1472 & 2.32 & 16.8 & Y & Y & Y & Y \\
J001705+071820 & 0.3185 & 11.20 & 8.29 & 4846 & 5.20 & 2.2 & Y & Y & Y & Y \\
J002459$-$090027 & 0.1926 & 9.35 & 7.11 & 1925 & 2.82 & 16.9 & Y & Y & Y & Y \\
J004252+002730 & 0.1956 & 9.46 & 6.61 & 1311 & 2.19 & 9.9 & Y & Y & Y & Y \\
J004735+202523 & 0.1032 & 10.63 & 7.44 & 4185 & 6.88 & 6.5 & Y & Y & Y & Y \\
\bottomrule
\end{tabular}
\end{table}

\subsection{Strength of the broad line}
\label{sec:ratio}

The median of the published flux ratio of the broad to the narrow \ha\ line is 0.32 for
$\lmbh\leq6$ and 4.2 above 6.5. To compare the indicators, we have used the area under the
receiver operating characteristic curve (AUC). It describes how well a property predicts that
the line is detected at both dates, and is 0.5 without any information and 1 for a perfect
indicator. In the main test, the AUC is 0.84 (0.80--0.88) for the flux ratio, 0.80 for the mass,
0.79 for the luminosity of the broad line and 0.75 for its width. A logistic regression using
the logarithms of the ratio and of the mass shows that the mass adds no significant information
to the ratio ($p=0.15$), but the ratio adds information to the mass ($p=5\times10^{-15}$).
Criterion (iv) of the main test favours large ratios to some extent. In the forbidden-line test,
which has no such criterion, the flux ratio and the mass are equally good (0.81 and 0.80), and
each adds information to the other ($p<10^{-4}$). However, for $\lmbh\leq6.5$, the flux ratio is
the best indicator in the main test (0.79, compared with at most 0.67 for the others). In the
forbidden-line test, the flux ratio also has the highest AUC, but the difference is not
significant (0.65 against 0.57).

For $\lmbh\leq6$, 20 of the 30 galaxies with a ratio above unity are detected at both dates in
the main test, but only 14 of the 88 with a lower ratio. The fraction of real lines is estimated
to be 93 per cent (73--99) and 55 per cent (37--74), respectively. The line width does not
replace the ratio, as 17 of the 55 low-mass galaxies with a published FWHM below 1000\kms\ and
17 of the 63 with wider lines are detected at both dates. The estimated fractions of real lines,
59 per cent (37--81) and 82 per cent (63--95), differ more. The comparison with the matched
massive AGN gives no clear result on the influence of the host galaxy (Appendix~\ref{sec:s9}).

\subsection{Outflows, false detections and variable lines}
\label{sec:checks}

The result of the main test depends on the outflow component. Without this component, the number
of galaxies detected at both dates increases from 34 to 70 at low mass and from 183 to 196 at
high mass. The trend remains, but about half of the broad lines which are found at low mass
without an outflow disappear when it is included.

An outflow is not always visible in \oiii. We have simulated the DESI spectra of the low-mass
galaxies using their narrow lines and outflows, but without a broad line. The main test finds a
false broad line in 35 per cent of these spectra and the forbidden-line test in only 2 per cent.
This suggests that unrecognized outflows are the most probable contaminant, and they can also be
found in both spectra. The rate of 35 per cent is probably too high, as the simulated outflows
can contain a part of a real broad line. The result of the forbidden-line test depends partly on
the adopted limit of 0.7 for the forbidden lines of the outflow. With limits of 0.3 and 1.0, the
fractions at both dates are 20 and 39 per cent at low and 78 and 88 per cent at high mass.

The starburst galaxies were used to estimate the rate of false detections. The forbidden-line
test finds a broad line in 8 of the 30 DESI spectra, but it is weaker than 0.17 of the narrow
line in all of them, and none remains with the lower limits of the main test (95 per cent
interval 0--11 per cent). The catalogue is also not complete, as eight of the 59 AGN or
composite dwarfs without a published broad line have one in both tests and at both dates.

Large changes of the broad line are rare. From an inspection of the spectra, the broad line has
clearly appeared or become much stronger in four of the 361 galaxies outside the dwarf sample,
all above $10^{7}$\,\msun. Smaller changes of the weak lines at low mass cannot be excluded in
this way. However, 66 of the 118 low-mass lines are not detected in the DESI spectrum itself,
from which they were published, and this cannot be due to variability.

\section{Discussion}
\label{sec:discussion}

\subsection{Comparison with earlier results}
\label{sec:compare}

Earlier, \citet{guo26} retained four of the 50 DESI objects below $10^{5}$\,\msun. Their
catalogue contains 22 of our 118 low-mass galaxies. Of the 18 with a broad line of high
confidence in their fit, 12 are detected at both dates in our main test and 11 in the
forbidden-line test, but none of the other four is detected at both dates in either test. The
large number of missed outflows reported by \citet{pucha26} below 1000\kms\ is consistent with
the contamination by outflows. Our data show that the problem also exists for wider lines, which
were not part of their inspection. The difference between the 14 star-forming and the two AGN
dwarfs of \citet{baldassare16} is also observed here: 8 of our 39 dwarfs with star-forming line
ratios have a broad line at both dates, compared with 30 of the 42 dwarfs of our sample with AGN
or composite ratios and the same limit on the width ($p=6\times10^{-6}$).

\subsection{Low-mass end of the census}
\label{sec:number}

We have applied the measured fractions to the 486 galaxies with flag 0, $\lmbh\leq6$ and widths
of at least 700\kms\ (see Appendix~\ref{sec:s8} for details). The published line would be
confirmed in 152 (118--189) of them if a broad line is required at both dates in the main test,
in 196 (157--235) if it must be confirmed by the forbidden-line test, and in 300 (250--345) if
the inconclusive and contradictory cases of this test are left out. None of these three
scenarios gives the number of black holes, as a real line can be missed and a confirmed line can
still be due to an outflow. We have also assumed that the tested galaxies represent the others,
which are more distant and fainter.

A detection at both dates does not confirm the published mass. In the 14 low-mass galaxies which
pass both tests at both dates, our DESI width is typically 1.6 times the published one. The two
widths agree within a factor of 1.5 in seven of them, compared with 154 of the 166 such galaxies
above $10^{6.5}$\,\msun. Using our widths and fluxes, nine of the 14 masses would be above
$10^{6}$\,\msun.

\citet{guo26} reported that the DESI sample shows no apparent turnover at the low-mass end,
which they took as support for light seeds. The uncertain lines and masses should be taken into
account when the low-mass end is compared with models of black hole formation. We have not
estimated a corrected mass function or \mbh--\mstar\ relation, as our sample was selected by
black hole mass.

\subsection{Limitations}
\label{sec:limits}

Our results have four limitations. First, the expected numbers were estimated using the
published lines. If all their fluxes were 30 per cent too high, only 32 detections at both dates
would be expected at low mass, in agreement with the 34 observed. This is unlikely, as the
easily detectable lines which we do find have about the published flux (median ratio 1.0). Even
then, only 15 of the 21 lines which should easily be found are detected in the DESI spectra, and
the fraction of real lines becomes 83 per cent (67--95). Using the larger scatter which we
measure below $10^{6}$\,\msun\ (0.22 and 0.13\,dex), it is 80 per cent (64--94). Secondly, the
probability of a false detection is assumed. The fraction of real lines at low mass from the
main test decreases from 77 per cent for $a=0$ to 60 per cent for $a=0.35$, the rate from the
simulated outflows. If $a$ is fitted together with $f$, the fraction is 63 (40--82) per cent in
the main and 37 (11--62) per cent in the forbidden-line test. With respect to false detections,
the values in Table~\ref{tab:results} are more likely too high than too low. Thirdly, the older
spectra were taken with larger fibres (3 or 2\,arcsec; 1.5\,arcsec for DESI) and at lower
resolution. The narrow \ha\ flux in these fibres is only 1.20 and 1.13 times the DESI value, and
the fraction of detections at both dates above $10^{6.5}$\,\msun\ is nearly the same (85 and 87
per cent). The effect of the fibre is small on average, in agreement with \citet{liurong}.
Fourthly, the masses in the catalogue have errors of 0.5\,dex. If they are scattered by this
amount, the fraction at both dates changes from 29 to 34 per cent at low mass and from 86 to 80
per cent at high mass. A galaxy which fails our tests may still contain a black hole, as its
narrow lines are those of an AGN or a composite object, but its published mass remains
uncertain.

\section{Conclusions}
\label{sec:conclusions}

We have studied the broad \ha\ lines of 424 galaxies of the DESI DR1 catalogue using an older
SDSS spectrum. Above $10^{6.5}$\,\msun, the main test detects a broad line at both dates in 86
per cent of the galaxies, and the fraction of real lines is estimated to be 99 per cent, which
implies that the published lines are reliable. Below $10^{6}$\,\msun, the main test and the
forbidden-line test detect a broad line at both dates in only 34 and 33 of 118 galaxies,
respectively, but 44 and 58 are expected if all lines are real and constant. Of the lines which
the main test should easily find in the DESI spectrum, 38 per cent (25--54) are not confirmed.
The fraction of real lines is estimated to be 73 (59--86) per cent, and 75 (63--85) per cent
between $10^{6}$ and $10^{6.5}$\,\msun, or lower if false detections are more frequent. This
implies that the low-mass end of the census is contaminated.

At low mass, the flux ratio of the broad to the narrow line is the best indicator of a line
detected again in the main test, but a limit on the line width alone does not remove doubtful
objects. Unrecognized outflows are the most probable contaminant. The two tests treat the
outflow differently and often select different galaxies at low mass, and only 14 of the 118 pass
both of them at both dates. Even in these galaxies, our width is typically 1.6 times the
published one, and the masses remain uncertain. For objects below $10^{6}$\,\msun, we recommend
using the published mass only if both tests find the line at both dates and the widths agree
with the published one. The 14 galaxies which pass both tests (Table~\ref{tab:cand}) are
candidates for further observations.

\section*{Acknowledgements}

This research used data obtained with the Dark Energy Spectroscopic Instrument (DESI). DESI
construction and operations is managed by the Lawrence Berkeley National Laboratory. This
material is based upon work supported by the U.S. Department of Energy, Office of Science,
Office of High-Energy Physics, under Contract No. DE--AC02--05CH11231, and by the National
Energy Research Scientific Computing Center, a DOE Office of Science User Facility under the
same contract. Additional support for DESI was provided by the U.S. National Science Foundation
(NSF), Division of Astronomical Sciences under Contract No. AST-0950945 to the NSF's National
Optical-Infrared Astronomy Research Laboratory; the Science and Technology Facilities Council of
the United Kingdom; the Gordon and Betty Moore Foundation; the Heising-Simons Foundation; the
French Alternative Energies and Atomic Energy Commission (CEA); the National Council of
Humanities, Science and Technology of Mexico (CONAHCYT); the Ministry of Science and Innovation
of Spain (MICINN), and by the DESI Member Institutions:
\url{www.desi.lbl.gov/collaborating-institutions}. The DESI collaboration is honored to be
permitted to conduct scientific research on I'oligam Du'ag (Kitt Peak), a mountain with
particular significance to the Tohono O'odham Nation. Any opinions, findings, and conclusions or
recommendations expressed in this material are those of the author(s) and do not necessarily
reflect the views of the U.S. National Science Foundation, the U.S. Department of Energy, or any
of the listed funding agencies.

Funding for the Sloan Digital Sky Survey IV has been provided by the Alfred P. Sloan Foundation,
the U.S. Department of Energy Office of Science, and the Participating Institutions. SDSS-IV
acknowledges support and resources from the Center for High Performance Computing at the
University of Utah. The SDSS website is \url{www.sdss4.org}. SDSS-IV is managed by the
Astrophysical Research Consortium for the Participating Institutions of the SDSS Collaboration
including the Brazilian Participation Group, the Carnegie Institution for Science, Carnegie
Mellon University, Center for Astrophysics | Harvard \& Smithsonian, the Chilean Participation
Group, the French Participation Group, Instituto de Astrof\'isica de Canarias, The Johns Hopkins
University, Kavli Institute for the Physics and Mathematics of the Universe (IPMU) / University
of Tokyo, the Korean Participation Group, Lawrence Berkeley National Laboratory, Leibniz
Institut f\"ur Astrophysik Potsdam (AIP), Max-Planck-Institut f\"ur Astronomie (MPIA
Heidelberg), Max-Planck-Institut f\"ur Astrophysik (MPA Garching), Max-Planck-Institut f\"ur
Extraterrestrische Physik (MPE), National Astronomical Observatories of China, New Mexico State
University, New York University, University of Notre Dame, Observat\'ario Nacional / MCTI, The
Ohio State University, Pennsylvania State University, Shanghai Astronomical Observatory, United
Kingdom Participation Group, Universidad Nacional Aut\'onoma de M\'exico, University of Arizona,
University of Colorado Boulder, University of Oxford, University of Portsmouth, University of
Utah, University of Virginia, University of Washington, University of Wisconsin, Vanderbilt
University, and Yale University.

This research uses services or data provided by the SPectra Analysis and Retrievable Catalog Lab
(SPARCL) and the Astro Data Lab \citep{fitzpatrick14,nikutta20}, which are both part of the
Community Science and Data Center (CSDC) Program of NSF NOIRLab. NOIRLab is operated by the
Association of Universities for Research in Astronomy (AURA), Inc. under a cooperative agreement
with the U.S. National Science Foundation. We have used \textsc{numpy} \citep{numpy},
\textsc{scipy} \citep{scipy}, \textsc{pandas} \citep{pandas}, \textsc{astropy} \citep{astropy}
and \textsc{matplotlib} \citep{matplotlib}.

We used Anthropic Claude (Opus) for language editing, limited to improving grammar, clarity, and readability. We manually verified all AI-generated suggestions and implemented changes only when considered necessary. This research received no specific
grant from any funding agency in the public, commercial, or not-for-profit sectors.

\section*{Data Availability}

All the spectra used in this paper are public and can be obtained from the SPARCL service
(\url{https://astrosparcl.datalab.noirlab.edu}). The DESI broad-line catalogue is available at
\url{https://doi.org/10.5281/zenodo.21539891}. The results for the 424 galaxies and for the
comparison groups are listed in Appendix~\ref{sec:cat} and are available in machine-readable
form as ancillary files of this paper. The analysis code and the scripts that produce the
figures and the tables will be shared on reasonable request to the corresponding author.

\FloatBarrier

\appendix
\counterwithin{figure}{section}
\counterwithin{table}{section}
\counterwithin{equation}{section}
\renewcommand{\thefigure}{\thesection\arabic{figure}}
\renewcommand{\thetable}{\thesection\arabic{table}}
\renewcommand{\theequation}{\thesection\arabic{equation}}
\makeatletter
\newcommand{\appendixname@section}{Appendix }
\newcommand{\appendixcolon@section}{:}
\renewcommand{\@seccntformat}[1]{\csname appendixname@#1\endcsname\csname the#1\endcsname\csname
appendixcolon@#1\endcsname\quad}
\makeatother

\section{Details of the main test}
\label{sec:s1}

\subsection{Spectra}

All the wavelengths are given in vacuum and in the rest frame of the published redshift. Pixels
which are flagged in the DESI spectrum or have no inverse variance are not used. If SPARCL holds
more than one DESI spectrum with the published TARGETID, from different programmes of the
survey, the one with the highest S/N near \ha\ is used. There are several such spectra for 31 of
the 424 galaxies, seven of them with $\lmbh\leq6$, and only one for the other 393. The fits do
not correct for the instrumental resolution, and all the widths are observed widths. The
instrumental widths of all the spectrographs are much smaller than the lower limit of
700\kms\ for a broad line.

\subsection{Stellar continuum}

The spectrum between 3900 and 7000\,\AA\ is rebinned to steps of 69\kms\ and fitted with
\textsc{ppxf} and the E-MILES templates distributed with it (file
\texttt{spectra\_emiles\_9.0.npz}). We have used every second age and every second metallicity
of these templates. The fit has two moments (velocity between $-400$ and 400\kms, dispersion
between 20 and 500\kms) and an additive polynomial of degree 4. The emission lines are masked by
$\pm700$\kms, H\,$\gamma$ by $\pm2000$\kms\ and H\,$\beta$ by $\pm4000$\kms. The region of
\ha\ (6400--6800\,\AA) is masked completely, so that a broad line cannot be absorbed by the
stellar model.

\subsection{Outflow in \texorpdfstring{[O\,{\small III}]}{[O III]}}

The \oiii\ doublet is fitted between 4925 and 5055\,\AA\ with a linear continuum and a flux
ratio of 2.98. The first component has a velocity within $\pm400$\kms\ and a dispersion of
25--400\kms\ (25--350\kms\ if there are two components). The second component has a velocity
between $-900$ and 500\kms\ and a dispersion between 1.3 times that of the first one and
900\kms. It is kept if the BIC decreases by at least 10 for three additional parameters.

\subsection{Region of \texorpdfstring{\ha}{H alpha}}

The \ha\ region is fitted between 6430 and 6800\,\AA, without 6665--6692\,\AA\ (He\,{\sc
i}\,6678). The model consists of a linear continuum, narrow \ha, the \nii\ doublet with a fixed
flux ratio of 2.96, and the two \sii\ lines with free fluxes. All the narrow lines are Gaussian
with one velocity ($\pm400$\kms) and one dispersion (25--350\kms). If \oiii\ has an outflow
component, three further profiles with its velocity and width are added for \ha, \nii\ and \sii,
with free fluxes. The broad \ha\ line is one Gaussian with a velocity within $\pm1500$\kms\ and
an FWHM of 400--12\,000\kms.

For given velocities and widths, the fluxes are the solution of a linear least-squares problem
with non-negative line fluxes. The velocities and widths are found with the Nelder--Mead method,
which is started from two widths of the narrow lines and from FWHM of 900, 2000 and 4500\kms\ of
the broad line. The best of these fits is used.

The two models are compared with
\begin{equation}
\Delta{\rm BIC}=\frac{\chi^2_{\rm N}-\chi^2_{\rm B}}{\max(1,\chi^2_{\rm red})}-3\ln n ,
\end{equation}
where $\chi^2_{\rm N}$ and $\chi^2_{\rm B}$ belong to the models without and with the broad
line, $\chi^2_{\rm red}$ is the reduced $\chi^2$ of the model with the broad line, $n$ is the
number of pixels and 3 is the number of additional parameters. Both values are divided by the
same factor and can be compared. The neighbouring pixels are treated as independent. A broad
line of zero flux has no defined width, and the limit of 10 does not correspond to a formal
significance. We have estimated its effect using simulations (Appendix~\ref{sec:s3}). The error
of the broad flux is obtained from the covariance matrix of the linear parameters, and it is
multiplied by the square root of the same factor. The narrow \ha\ flux, which is used for the
flux ratio, includes the outflow. A spectrum is not usable if fewer than 90 pixels of the fitted
region, or fewer than 10 pixels within 900\kms\ of \ha, are good. This is the case for the older
spectrum of five galaxies of the sample and of three galaxies of the comparison groups. Four
other galaxies of these groups have older spectra only at distances of more than 1\,arcsec,
which are not used.

\section{Details of the forbidden-line test}
\label{sec:s2}

The same region and the same narrow lines are used. The \oiii\ doublet is used only for the
starting values of the fit. The outflow component has a velocity within $\pm900$\kms\ and an
FWHM of 150--2500\kms, which must be at least 1.3 times that of the narrow lines. Its
\nii/\ha\ and \sii/\ha\ ratios must be at least 0.7 times those of the narrow lines in model N;
larger ratios are allowed. The broad line has a velocity within $\pm900$\kms\ and an FWHM of
250--12\,000\kms\ and at least 1.3 times that of the narrow lines in model B, and of
600--12\,000\kms\ and at least 1.2 times that of the outflow in model BO. The models N, B, O and
BO have 8, 11, 13 and 16 parameters. Their BIC values are calculated with the same factor for
the errors, namely the reduced $\chi^2$ of the best of the four fits if it is above unity.

The result is a broad line if the better of B and BO is preferred over the better of N and O by
at least 10 and the FWHM of the broad line is at least 500\kms. Otherwise, it is no broad line
if N or O is preferred over B by at least 10, and inconclusive in the other cases. The first
condition has priority: a galaxy in which BO is the best model has a broad line, even if N or O
is preferred over B alone. If the BIC difference is at least 10 but the FWHM is below 500\kms,
the result is inconclusive, or no broad line for an FWHM below 400\kms; the second case does not
occur in our data. The BIC values of all four models are given in the ancillary files.

\section{Simulations}
\label{sec:s3}

\subsection{Sensitivity}

For each galaxy, the published broad line is added to the best narrow-line model of its own DESI
and SDSS spectrum, with Gaussian noise which follows the errors of this spectrum. The flux is
the published ratio of the broad to the narrow line multiplied by our narrow \ha\ flux in the
DESI spectrum. For the older spectrum it is multiplied by 1.03, the median ratio of the broad
fluxes in the older and in the DESI spectra for the lines above $10^{6.5}$\,\msun\ which are
detected at both dates (standard deviation of 0.22\,dex).

Our fluxes and widths differ from the published ones, although both were obtained from the DESI
spectra. For the lines which are detected in the DESI spectra in the main test, the standard
deviation of the difference (from the median absolute deviation) was found to be 0.22\,dex in
the flux and 0.13\,dex in the width for $\lmbh\leq6$, 0.17 and 0.07\,dex for 6--6.5, and 0.13
and 0.04\,dex above 6.5. If a line is close to one of the limits of the test, such a difference
can decide whether it is detected. To include this effect, the flux and the width of the added
line are multiplied in each realization by random factors with a lognormal distribution and the
standard deviations of 0.17 and 0.07\,dex of the middle range, in which the lines are weak but
mostly detected. In each realization, the same factors are used for the DESI and the SDSS
spectrum of a galaxy, as the line is assumed to be the same at both dates.

The spectra are then fitted in the same way as the observed ones, with the same starting values.
There are 100 realizations for the main test. For the forbidden-line test, which is slower,
there are 30 for $\lmbh\leq6$ and 10 for higher masses. The mean fractions of recoveries are
listed in Table~\ref{tab:s1}.

If a line is found in $k$ of $n$ realizations, we use $s=(k+0.25)/(n+0.5)$, which is the mean of
the probability distribution of $s$ for a beta(0.25,\,0.25) prior. The likelihood of the
fraction of real lines is linear in each $s_i$. This implies that the uncertainty from the
limited number of realizations is fully included when this mean value is used. The expected
number of detections at both dates is calculated in the same way from the number of realizations
in which the line is found in both spectra.

\begin{table}[htbp]
\centering
\caption{Mean fraction $k/n$ of the simulated lines that are recovered, without the prior. The
limits in the last two columns are the lower limits of the main test on the width (700\kms) and
on the flux ratio (0.20).}
\label{tab:s1}
\small
\begin{tabular}{lcccccc}
\toprule
$\lmbh$ & \multicolumn{2}{c}{Main test} & \multicolumn{2}{c}{Forbidden-line test} & \multicolumn{2}{c}{Forbidden-line test} \\
 & & & & & \multicolumn{2}{c}{with limits} \\
 & DESI & SDSS & DESI & SDSS & DESI & SDSS \\
\midrule
$\lmbh\leq6$ & 0.56 & 0.43 & 0.68 & 0.57 & 0.51 & 0.41 \\
6--6.5 & 0.84 & 0.74 & 0.83 & 0.67 & 0.79 & 0.63 \\
$>$6.5 & 0.98 & 0.92 & 0.96 & 0.86 & 0.96 & 0.86 \\
\bottomrule
\end{tabular}
\end{table}

Table~\ref{tab:se} compares the number of galaxies with a broad line at both dates with the
number expected if all the lines are real and constant. Below $10^{6.5}$\,\msun, both tests find
fewer lines than expected. Above this mass, the forbidden-line test finds as many as expected,
and the main test finds slightly fewer. For $\lmbh\leq6$, the probability of detecting the
observed number of lines or fewer is $6\times10^{-3}$ in the main test and $7\times10^{-11}$ in
the forbidden-line test. If the loss of 6 per cent that the main test shows above
$10^{6.5}$\,\msun\ is also applied at low mass, $42\pm4$ lines are expected at both dates, and
the probability is 0.03. With this correction, the deficit of the main test at both dates is
only moderately significant. In the DESI spectra alone, the main test detects 52, 57 and 209
lines in the three mass ranges, compared with $66\pm4$, $74\pm2$ and $212\pm2$ expected. This
shows that the loss above $10^{6.5}$\,\msun\ is only observed if the two dates are compared.

The prior matters for the forbidden-line test above $10^{6}$\,\msun, where there are only 10
realizations for each galaxy. Without it, the expected numbers are 54.0 (6--6.5) and 178.8
($>$6.5) instead of 53.5 and 175.4; the other expected numbers change by less than 0.5.

\begin{table}[htbp]
\centering
\caption{Number of galaxies with a broad line at both dates, compared with the number expected
if all the lines are real and constant. The errors give the scatter of the number for the given
sensitivities. They do not include a possible error of the published fluxes (see
Appendix~\ref{sec:s4}).}
\label{tab:se}
\small
\begin{tabular}{lccccccc}
\toprule
$\lmbh$ & $N_2$ & \multicolumn{3}{c}{Main test} & \multicolumn{3}{c}{Forbidden-line test} \\
 & & Found & Expected & Ratio & Found & Expected & Ratio \\
\midrule
$\lmbh\leq6$ & 118 & 34 & 44$\,\pm\,$4 & 0.77 & 33 & 58$\,\pm\,$4 & 0.57 \\
6--6.5 & 87 & 45 & 61$\,\pm\,$3 & 0.74 & 32 & 54$\,\pm\,$3 & 0.60 \\
$>$6.5 & 214 & 183 & 194$\,\pm\,$3 & 0.94 & 180 & 175$\,\pm\,$4 & 1.03 \\
\bottomrule
\end{tabular}
\end{table}

\subsection{False detections}

To estimate the rate of false detections, we have simulated the DESI spectra of the 118 galaxies
with $\lmbh\leq6$ from the better of the models N and O, i.e. with narrow lines and, if needed,
an outflow, but without a broad line. The noise is the same as above, and there are 100
realizations of each galaxy for the main test and 30 for the forbidden-line test. The main test
finds a false broad line in 35 per cent of the realizations, the forbidden-line test in 2.1 per
cent, and the forbidden-line test with the lower limits of the main test on the width and on the
flux ratio in 1.8 per cent. The high rate of the main test is due to outflows which are present
in \ha, \nii\ and \sii\ but are not detected in \oiii.

The rate of the main test is probably too high. The simulated spectra follow the best model
without a broad line. If a galaxy has a real broad line, this model describes a part of it as an
outflow, and the main test then finds it again. In agreement with this, the false detections are
concentrated in the galaxies in which the main test also finds a line in the observed DESI
spectrum (70 per cent of the realizations, compared with 8 per cent for the other galaxies). The
forbidden-line test does not have this problem, as it compares the outflow and the broad line
directly. The simulations assume that an outflow has Gaussian lines, and false detections due to
other line profiles are not included in either test.

The 30 starburst galaxies give a second estimate of the rate of false detections. The
forbidden-line test finds a broad line in the DESI spectrum of eight of them, with flux ratios
between 0.03 and 0.17. None of them passes the lower limit of 0.20 of the main test. The main
test finds a broad line in two of the DESI spectra, but this is not an independent check, as the
fitting code was developed using these galaxies.

\section{Fraction of real lines for other assumptions}
\label{sec:s4}

In Section~\ref{sec:real}, the fraction of real lines $f$ was estimated from the DESI spectra
alone (equation~\ref{eq:real}). It can also be estimated from the two spectra together. We
assume that a real line is present at both dates. The probability of the two results $d_1$ and
$d_2$ of a galaxy (1 for a detection and 0 otherwise) is then
\begin{equation}
P(d_1,d_2)=f\,q(d_1,d_2)+(1-f)\prod_{j=1}^{2}a^{d_j}(1-a)^{1-d_j} ,
\end{equation}
where $q(d_1,d_2)$ is the probability of these two results in the simulations of the galaxy. If
they occur in $k$ of $n$ realizations, we use $q=(k+0.125)/(n+0.5)$. This assumes that the line
is constant and that false detections are independent at the two dates. Table~\ref{tab:s2} lists
the results for different probabilities $a$ of a false detection. The last value of $a$ is the
rate of the main test in the simulations (Appendix~\ref{sec:s3}). For the forbidden-line test
with the limits, the simulations (1.8 per cent) and the starburst galaxies (0--11 per cent)
allow values of $a$ between 0.02 and 0.11, for which 75 to 65 per cent of the lines are real.
The values from the two spectra and from the DESI spectrum alone agree within the intervals.
Above $10^{6.5}$\,\msun, the two spectra give 97 (93--99) per cent in the main test.

\begin{table}[htbp]
\centering
\caption{Percentage of real lines for $\lmbh\leq6$ and different probabilities $a$ of a false
detection, with 95 per cent credible intervals. The lower limits of the main test on the width
and on the flux ratio were also applied in the forbidden-line test.}
\label{tab:s2}
\small
\begin{tabular}{lcccc}
\toprule
$a$ & \multicolumn{2}{c}{Main test} & \multicolumn{2}{c}{Forbidden-line test} \\
 & DESI & Both & DESI & Both \\
\midrule
0 & 77 (64--89) & 86 (74--95) & 79 (66--90) & 80 (68--90) \\
0.05 & 73 (59--86) & 77 (63--88) & 72 (56--85) & 66 (52--79) \\
0.10 & 71 (55--85) & 74 (59--86) & 66 (50--81) & 59 (44--73) \\
0.20 & 66 (47--82) & 70 (54--84) & 56 (36--73) & 52 (36--67) \\
0.30 & 61 (39--80) & 70 (53--84) & 45 (23--66) & 50 (33--66) \\
0.35 & 60 (36--79) & 70 (53--84) & 40 (16--63) & 51 (33--67) \\
\bottomrule
\end{tabular}
\end{table}

The probability $a$ can also be fitted together with $f$. For a uniform prior of $a$ between 0
and 0.6 and $\lmbh\leq6$, the main test gives a best value of $a=0.25$ and 63 (40--82) per cent
of real lines. This fraction is the median of its probability distribution, which includes all
the values of $a$. The adopted value of 0.05 is consistent with the data ($2\Delta\ln L=2.7$).
For the forbidden-line test with the limits, the result is $a=0.43$ and 37 (11--62) per cent,
and $a=0.05$ describes the data less well ($2\Delta\ln L=20$). The reason is that this test
finds a broad line in 10 of the 29 galaxies in which the published line is recovered in at most
20 per cent of the simulations, but only about two are expected. These lines are typically twice
as wide as the published ones, which implies that they are not the published lines. For
$a>0.05$, all the fractions of real lines are lower, and the values in Table~\ref{tab:results}
are more likely too high than too low.

The estimates use the published lines. If all their fluxes are 30 per cent too high, the mean
sensitivities of the main test for $\lmbh\leq6$ decrease to 0.42 in the DESI and 0.32 in the
SDSS spectra. The expected number of detections at both dates is then 32, which agrees with the
34 observed ($p=0.8$). The fraction of real lines, which depends on the individual galaxies and
not only on their total number, becomes 83 (67--95) per cent. However, there is no sign of such
an error. For the lines which are recovered in at least 80 per cent of the simulations
(Table~\ref{tab:s2b}) and are detected in the DESI spectrum, our flux is typically 1.0 times the
published one. Weaker lines cannot be used for this comparison, as they are only detected if
they are brighter than published. If the larger scatter of the lines detected below
$10^{6}$\,\msun\ (0.22 and 0.13\,dex) is used in the simulations, the expected number is 43
($p=0.02$), and 80 (64--94) per cent of the lines are real.

Table~\ref{tab:s2b} gives a test that needs no correction. It contains only the lines which are
recovered in at least 80 per cent of the simulated spectra; the numbers for a limit of 90 per
cent are also given. If all of them were real and constant, most of them would be detected. This
is the case above $10^{6.5}$\,\msun\ but not below. For fluxes lower by 30 per cent, 15 of 21
(71 per cent, 50--86) such lines are detected in the DESI spectra at $\lmbh\leq6$.

\begin{table}[htbp]
\centering
\caption{Detected lines among those that should easily be found, i.e. that are recovered in at
least 80 or 90 per cent of the simulated spectra. The percentage and its 95 per cent interval
are given in parentheses. For both dates, the line must be recovered in both spectra in this
percentage of the simulations. In the two rows for both tests, the DESI spectrum is used, and
the line must be recovered in at least 80 per cent of the simulations of each test. The limits
are the lower limits of the main test on the width and on the flux ratio.}
\label{tab:s2b}
\footnotesize
\setlength{\tabcolsep}{3.6pt}
\begin{tabular}{llccc}
\toprule
Test and spectrum & Recovered & $\lmbh\leq6$ & 6--6.5 & $>$6.5 \\
\midrule
Main test, DESI & 80 per cent & 24 of 39 (62, 46--75) & 50 of 67 (75, 63--84) & 205 of 210 (98, 95--99) \\
 & 90 per cent & 16 of 22 (73, 52--87) & 46 of 60 (77, 65--86) & 201 of 204 (99, 96--99) \\
Main test, both dates & 80 per cent & 9 of 18 (50, 29--71) & 32 of 50 (64, 50--76) & 170 of 189 (90, 85--93) \\
 & 90 per cent & 7 of 9 (78, 45--94) & 26 of 39 (67, 51--79) & 157 of 170 (92, 87--95) \\
Forbidden-line test with limits, DESI & 80 per cent & 19 of 29 (66, 47--80) & 42 of 61 (69, 56--79) & 199 of 206 (97, 93--98) \\
 & 90 per cent & 16 of 24 (67, 47--82) & 34 of 52 (65, 52--77) & 192 of 198 (97, 94--99) \\
Detected by both tests & 80 per cent & 14 of 26 (54, 35--71) & 32 of 54 (59, 46--71) & 193 of 202 (96, 92--98) \\
Detected by neither test & 80 per cent & 4 of 26 (15, 6--34) & 7 of 54 (13, 6--24) & 2 of 202 (1, 0--4) \\
\bottomrule
\end{tabular}
\end{table}

Table~\ref{tab:miss} lists the 15 lines with $\lmbh\leq6$ which the main test should easily find
in the DESI spectrum but does not. In 13 of them, the BIC still favours an additional broad
component. It does not fulfil the other criteria, as it is narrower than 700\kms\ (8 lines),
weaker than 0.20 of the narrow line (8) or has an S/N below 5 (3); several criteria can fail for
the same line. An FWHM of 400\kms\ is the lower limit of the fit. The flux of this component is
typically 0.39 times and its width 0.66 times the published value. In the other two galaxies, no
additional component is needed. Of the 15 galaxies, 13 have an outflow in \oiii. The
forbidden-line test finds a broad line in 12 of the 15 DESI spectra, and in 8 of them if the
lower limits on the width and on the flux ratio are applied.

\begin{table}[htbp]
\centering
\caption{Lines with $\lmbh\leq6$ that are recovered by the main test in at least 80 per cent of
the simulated DESI spectra but not detected in the observed one. $\Delta$BIC, FWHM
(km\,s$^{-1}$), S/N and flux ratio are those of the broad component of the main test in the DESI
spectrum. The criteria that are not fulfilled are those of Section~\ref{sec:main}. The last two
columns give the results of the forbidden-line test (Y: broad line; N: no broad line; I:
inconclusive); an asterisk marks a broad line that also fulfils the lower limits of the main
test on the width and on the flux ratio.}
\label{tab:miss}
\footnotesize
\begin{tabular}{lcccccccc}
\toprule
Name & $\log(\mbh/\msun)$ & $\Delta$BIC & FWHM & S/N & Flux ratio & Not fulfilled & \multicolumn{2}{c}{Forbidden-line test} \\
 & published & & & & & & DESI & SDSS \\
\midrule
J032519$-$004102 & 5.74 & 35 & 977 & 4.9 & 0.13 & (iii), (iv) & Y* & N \\
J082601+080809 & 5.75 & 87 & 1377 & 10.6 & 0.19 & (iv) & Y* & N \\
J104350+064546 & 5.77 & 587 & 666 & 27.7 & 0.52 & (ii) & Y & N \\
J105150+332555 & 5.85 & 302 & 702 & 8.5 & 0.07 & (iv) & Y* & N \\
J111454+470217 & 5.70 & 53 & 481 & 7.3 & 0.12 & (ii), (iv) & Y* & Y* \\
J112703+435236 & 5.82 & 94 & 1483 & 4.6 & 0.06 & (iii), (iv) & Y & N \\
J115250+542150 & 5.85 & 36 & 400 & 5.3 & 0.06 & (ii), (iv) & Y* & N \\
J121035+002819 & 5.93 & $-$7 & 4997 & 3.5 & 0.17 & (i), (iii), (iv) & Y* & N \\
J122708+312343 & 5.67 & 143 & 609 & 13.3 & 1.15 & (ii) & Y* & Y* \\
J130724+085144 & 5.97 & 337 & 400 & 22.9 & 0.52 & (ii) & Y & N \\
J132209+331005 & 5.91 & 1 & 3017 & 3.5 & 0.13 & (i), (iii), (iv) & I & N \\
J132428+044629 & 5.57 & 128 & 400 & 9.6 & 0.15 & (ii), (iv) & I & Y* \\
J132856+170329 & 5.98 & 42 & 1462 & 4.5 & 0.77 & (iii) & I & I \\
J144012+452726 & 5.92 & 111 & 687 & 5.1 & 0.03 & (ii), (iv) & Y & N \\
J153908+322425 & 5.35 & 208 & 436 & 15.7 & 0.23 & (ii) & Y* & Y* \\
\bottomrule
\end{tabular}
\end{table}

\section{Results of the forbidden-line test at both dates}
\label{sec:s5}

Table~\ref{tab:s3} lists the results of the forbidden-line test for all the combinations of the
two spectra. In this paper, a galaxy counts as detected at both dates only if both spectra have
a broad line (first number of the first row). It is confirmed if the DESI spectrum has a broad
line and the older one has a broad line or is inconclusive, and rejected if the DESI spectrum
has no broad line and the older one has none or is inconclusive.

\begin{table}[htbp]
\centering
\caption{Number of galaxies for each combination of results of the forbidden-line test.}
\label{tab:s3}
\small
\begin{tabular}{llccc}
\toprule
$\lmbh$ & DESI spectrum & \multicolumn{3}{c}{Older spectrum} \\
 & & Broad line & Inconclusive & No broad line \\
\midrule
$\lmbh\leq6$ & Broad line & 33 & 12 & 32 \\
 & Inconclusive & 5 & 3 & 1 \\
 & No broad line & 4 & 11 & 17 \\
\midrule
6--6.5 & Broad line & 32 & 10 & 10 \\
 & Inconclusive & 4 & 3 & 0 \\
 & No broad line & 0 & 10 & 18 \\
\midrule
$>$6.5 & Broad line & 180 & 18 & 6 \\
 & Inconclusive & 4 & 1 & 0 \\
 & No broad line & 1 & 3 & 1 \\
\bottomrule
\end{tabular}
\end{table}

\section{Agreement of the two tests}
\label{sec:s6}

Table~\ref{tab:s4} compares the two tests for the same galaxies. Cohen's $\kappa$ is 1 for
perfect agreement and 0 for the agreement expected by chance. At low mass the agreement is poor,
although the two tests detect nearly the same number of lines. The $p$ values are those of the
exact McNemar test for each mass range; they are not corrected for the number of ranges.

\begin{table}[htbp]
\centering
\caption{Detections at both dates in the two tests.}
\label{tab:s4}
\small
\begin{tabular}{lcccccc}
\toprule
$\lmbh$ & $N_2$ & Both tests & Main only & Forbidden only & $\kappa$ & $p$ (McNemar) \\
\midrule
$\lmbh\leq6$ & 118 & 14 & 20 & 19 & 0.19 & 1.00 \\
6--6.5 & 87 & 23 & 22 & 9 & 0.29 & 0.03 \\
$>$6.5 & 214 & 166 & 17 & 14 & 0.44 & 0.72 \\
\bottomrule
\end{tabular}
\end{table}

The two tests treat the outflow differently. The main test takes its velocity and width from
\oiii\ and fits only its fluxes in \ha, \nii\ and \sii. The forbidden-line test fits the outflow
to these three lines and requires that it is observed in \nii\ and \sii. Table~\ref{tab:oiii}
lists the detections in the DESI spectra for galaxies with and without an outflow in \oiii. At
low mass, the main test finds fewer lines in the galaxies with such an outflow, and the
forbidden-line test finds more, although the sensitivities are similar in the two groups. The
main test can assign a part of a broad \ha\ line to the \oiii\ outflow, even if \nii\ and
\sii\ do not require it. If there is no outflow in \oiii, it cannot recognize one in the other
lines. The forbidden-line test takes a wing of \ha\ for a broad line if the wing is stronger
than expected for an outflow with the assumed ratios of the forbidden lines. This comparison
shows why the results differ; it does not show which of the lines are real. The widths also
point to outflows: for the galaxies below $10^{6.5}$\,\msun\ with an outflow in \oiii, the
published broad line is typically only 2.1 times as wide as this outflow if the main test does
not detect it at both dates, and 3.0 times if it does.

\begin{table}[htbp]
\centering
\caption{Detected lines in the DESI spectra of galaxies with and without an outflow in \oiii.
The percentage and its 95 per cent interval are given in parentheses, $s$ is the mean fraction
of the simulated lines that are recovered, and $p$ is the probability from Fisher's exact test
that the two groups have the same percentage. The forbidden-line test is used with the lower
limits of the main test on the width and on the flux ratio.}
\label{tab:oiii}
\footnotesize
\begin{tabular}{llccccc}
\toprule
$\lmbh$ & Test & \multicolumn{2}{c}{With outflow} & \multicolumn{2}{c}{Without outflow} & $p$ \\
 & & Detected & $s$ & Detected & $s$ & \\
\midrule
$\lmbh\leq6$ & Main & 18 of 65 (28, 18--40) & 0.56 & 34 of 53 (64, 51--76) & 0.56 & $9\times10^{-5}$ \\
 & Forbidden-line & 36 of 65 (55, 43--67) & 0.50 & 18 of 53 (34, 23--47) & 0.52 & $0.03$ \\
6--6.5 & Main & 28 of 49 (57, 43--70) & 0.82 & 29 of 39 (74, 59--85) & 0.87 & $0.1$ \\
 & Forbidden-line & 29 of 49 (59, 45--72) & 0.80 & 17 of 39 (44, 29--59) & 0.78 & $0.2$ \\
$>$6.5 & Main & 188 of 197 (95, 92--98) & 0.98 & 21 of 21 (100, 85--100) & 0.96 & $1.0$ \\
 & Forbidden-line & 187 of 197 (95, 91--97) & 0.96 & 20 of 21 (95, 77--99) & 0.91 & $1.0$ \\
\bottomrule
\end{tabular}
\end{table}

The best models of the two tests can be compared with each other, if the same factor for the
errors is used. In the DESI spectra of the 118 galaxies with $\lmbh\leq6$, the two tests
contradict each other in 61 cases: 17 lines are found by the main test and rejected by the other
one, and 44 are found only by the forbidden-line test, 20 of them below the lower limits of the
main test on the width or on the flux ratio. In 49 of these spectra, the best model of the
forbidden-line test has a BIC lower by at least 10 than the best model of the main test. The
opposite is the case in two spectra. Between 6 and 6.5, the two tests contradict each other in
28 spectra, and the model of the forbidden-line test is better in 25 of them. This implies that
the outflow observed in \oiii\ is often not a good description of the lines near \ha.

\begin{figure}[htbp]
\centering
\includegraphics[width=0.9\textwidth]{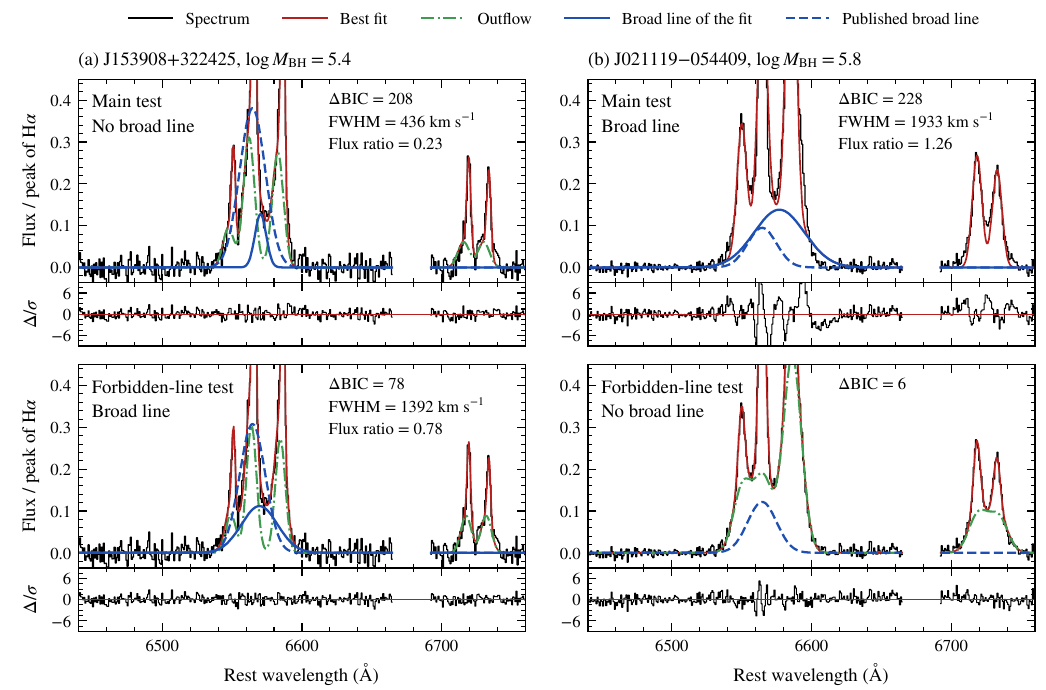}
\caption{DESI spectra of two galaxies for which the two tests give different results: (a) no
broad line in the main test and a broad line in the forbidden-line test; (b) the opposite case.
The upper row shows the main test, the lower row the forbidden-line test. The lines and colours
are those of Fig.~\ref{fig:examples}. The width and the flux ratio are those of the broad
component of the fit. The peaks of the strong lines lie outside the plotted range.}
\label{fig:s1}
\end{figure}

Fig.~\ref{fig:s1} shows two examples. In J153908+322425, the main test describes most of the
broad base of \ha\ with the \oiii\ outflow, and the additional component has an FWHM of only
436\kms, although it improves the fit clearly. The forbidden-line test finds a broad line of
1392\kms. In J021119$-$054409, there is no outflow in \oiii. The main test describes the wings
of the lines with a broad \ha\ line, which leaves large residuals in \nii\ and \sii. The
forbidden-line test finds an outflow in all the lines and needs no broad line.

Table~\ref{tab:cand} lists the 14 galaxies with $\lmbh\leq6$ in which both tests find a broad
line at both dates. Our DESI width in the main test agrees with the published one within a
factor of 1.5 in seven of them, compared with 154 of the 166 such galaxies above
$10^{6.5}$\,\msun; the median ratio of the two widths is 1.63 at low mass and 1.06 at high mass.
In J213439$-$071642, the four fits give 4900--7000\kms, but the published width is 825\kms. The
published line of this galaxy is too weak to be found by our tests in the simulations, which
implies that the component found by us is not the published line. The masses of the catalogue
follow the relation of \citet{reines13}, $\mbh\propto L_{\rm H\alpha}^{0.47}\,{\rm
FWHM}^{2.06}$. With our fluxes and widths of the main test, nine of the 14 masses would be above
$10^{6}$\,\msun. We do not list new masses, as the width depends on the test and on the
spectrum.

\begin{table}[htbp]
\centering
\caption{The 14 galaxies with $\lmbh\leq6$ in which both tests find a broad line at both dates.
The columns give the published black hole mass, flux ratio and FWHM, our flux ratio in the main
test (DESI spectrum), and our FWHM in the two tests and the two spectra. All the widths are in
km\,s$^{-1}$.}
\label{tab:cand}
\footnotesize
\begin{tabular}{lcccccccc}
\toprule
Name & $\log(\mbh/\msun)$ & \multicolumn{2}{c}{Flux ratio} & \multicolumn{5}{c}{FWHM} \\
 & published & Published & Main, & Published & Main, & Main, & Forbidden, & Forbidden, \\
 & & & DESI & & DESI & SDSS & DESI & SDSS \\
\midrule
J032440$-$004053 & 5.88 & 1.06 & 1.39 & 1175 & 801 & 1539 & 1333 & 1539 \\
J074345+480813 & 5.47 & 1.22 & 0.72 & 953 & 2703 & 2396 & 2876 & 3369 \\
J100623+095403 & 5.98 & 1.46 & 1.80 & 1395 & 2059 & 4442 & 2365 & 4043 \\
J102103+034610 & 5.69 & 1.33 & 0.96 & 958 & 1179 & 3443 & 1179 & 3443 \\
J104417+014807 & 5.88 & 0.21 & 0.45 & 1062 & 1297 & 1481 & 1579 & 1749 \\
J111847$-$015930 & 5.81 & 1.89 & 1.64 & 715 & 711 & 904 & 724 & 904 \\
J122711+630646 & 5.90 & 1.27 & 0.46 & 992 & 1890 & 1577 & 1404 & 1439 \\
J132305$-$000920 & 5.77 & 1.84 & 2.07 & 809 & 1470 & 1083 & 1470 & 1083 \\
J143552+341345 & 5.46 & 4.25 & 1.77 & 749 & 1343 & 1484 & 1325 & 4556 \\
J152706+335813 & 5.44 & 1.19 & 1.17 & 817 & 814 & 1028 & 814 & 1028 \\
J155807+120412 & 5.93 & 1.64 & 1.51 & 1676 & 1847 & 2264 & 1551 & 2269 \\
J161907+055512 & 5.95 & 3.91 & 1.16 & 1025 & 2104 & 1858 & 2104 & 1858 \\
J165620+341553 & 5.92 & 2.82 & 1.77 & 713 & 1365 & 1327 & 1948 & 2407 \\
J213439$-$071642 & 5.37 & 0.10 & 0.21 & 825 & 4920 & 5917 & 5321 & 7022 \\
\bottomrule
\end{tabular}
\end{table}

\section{Robustness of the trend}
\label{sec:s7}

Table~\ref{tab:s5} lists the percentage of galaxies with a broad line at both dates for other
choices of the sample and of the tests. For each of these choices, the percentage above
$10^{6.5}$\,\msun\ is higher than below $10^{6}$\,\msun. If the upper limit of 9900\kms\ on the
width is also applied in the forbidden-line test with limits, the percentages are 20, 31 and 79.
If Gaussian errors of 0.5\,dex are added to the published masses, the mean percentages of 1000
realizations are 34 ($\lmbh\leq6$) and 80 ($>$6.5) in the main test.

The indicators of Section~\ref{sec:ratio} were compared for the 419 galaxies with a usable older
spectrum. The intervals of the AUC values and of their differences are from 4000 bootstrap
samples of the galaxies. The logistic regression uses the logarithm of the flux ratio and
$\lmbh$, and the $p$ values are those of the likelihood-ratio test between the models with one
and with both variables. For the 205 galaxies with $\lmbh\leq6.5$, the AUC of the flux ratio is
higher than that of the mass, the luminosity and the width by 0.12 (0.04 to 0.20), 0.16 (0.08 to
0.25) and 0.21 (0.11 to 0.31) in the main test, and by 0.10 (0.00 to 0.20), 0.08 ($-$0.02 to
0.18) and 0.20 (0.08 to 0.31) in the forbidden-line test.

\begin{table}[htbp]
\centering
\caption{Percentage of galaxies with a broad line at both dates for different choices, with 95
per cent Wilson intervals. $N_2$ is the number of galaxies with a usable older spectrum.}
\label{tab:s5}
\footnotesize
\setlength{\tabcolsep}{5pt}
\begin{tabular}{lcccccc}
\toprule
Choice & \multicolumn{2}{c}{$\lmbh\leq6$} & \multicolumn{2}{c}{6--6.5} & \multicolumn{2}{c}{$>$6.5} \\
 & Per cent & $N_2$ & Per cent & $N_2$ & Per cent & $N_2$ \\
\midrule
Main test & 29 (21--38) & 118 & 52 (41--62) & 87 & 86 (80--90) & 214 \\
\quad redshift below 0.15 & 26 (18--35) & 109 & 54 (42--65) & 71 & 88 (78--93) & 80 \\
\quad SDSS galaxy targets & 27 (19--37) & 95 & 48 (36--61) & 56 & 77 (64--87) & 53 \\
\quad without the dwarfs & 29 (21--39) & 97 & 52 (41--63) & 71 & 85 (79--89) & 188 \\
\quad SDSS spectrograph (3\,arcsec) & 27 (20--36) & 110 & 53 (42--64) & 75 & 85 (79--90) & 159 \\
\quad BOSS spectrograph (2\,arcsec) & 50 (22--78) & 8 & 42 (19--68) & 12 & 87 (76--94) & 55 \\
\quad without an outflow component & 59 (50--68) & 118 & 76 (66--84) & 87 & 92 (87--95) & 214 \\
\quad FWHM above 500\kms\ and flux ratio above 0.10 & 45 (36--54) & 118 & 59 (48--68) & 87 & 86 (81--90) & 214 \\
Forbidden-line test & 28 (21--37) & 118 & 37 (27--47) & 87 & 84 (79--88) & 214 \\
\quad with FWHM above 700\kms\ and flux ratio above 0.20 & 21 (15--29) & 118 & 32 (23--43) & 87 & 84 (78--88) & 214 \\
\quad lower limit of 0.3 for the forbidden lines & 20 (14--28) & 118 & 32 (23--43) & 87 & 78 (72--83) & 214 \\
\quad lower limit of 0.5 for the forbidden lines & 23 (16--31) & 118 & 32 (23--43) & 87 & 79 (74--84) & 214 \\
\quad lower limit of 1.0 for the forbidden lines & 39 (31--48) & 118 & 39 (29--50) & 87 & 88 (83--92) & 214 \\
\bottomrule
\end{tabular}
\end{table}

\section{Tested and untested galaxies}
\label{sec:s8}

Of the 486 galaxies with flag 0, $\lmbh\leq6$ and widths of at least 700\kms, 118 have an SDSS
spectrum. Table~\ref{tab:s6} compares them with the others. The tested galaxies are nearer,
their narrow \ha\ line is brighter, and their published flux ratio of the broad to the narrow
line is lower. To estimate the effect, we fitted a logistic regression for the probability $\pi$
of being tested, with the redshift, the stellar mass, the narrow \ha\ flux, the flux ratio, the
width and the S/N of the broad line and the narrow-line class as variables, and gave each tested
galaxy the weight $1/\pi$. The weighted fraction of detections at both dates is 36 (26--47) per
cent in the main test and 25 (17--34) per cent in the forbidden-line test, compared with 29 and
28 per cent without weights. The intervals are from 4000 bootstrap samples. The weights reduce
the effective number of galaxies, $(\sum w)^2/\sum w^2$, from 118 to 87. They correct only for
the variables which are included in the regression.

The numbers of confirmed lines in Section~\ref{sec:number} were calculated separately for flux
ratios below and above unity. There are 338 and 148 such galaxies among the 486, and 88 and 30
of them were tested. The number of successes in each group gives a beta distribution of the
fraction, for a beta(0.5,\,0.5) prior, and the intervals are from 200\,000 random values of
these fractions. In the third scenario, the 45 galaxies with inconclusive or contradictory
results are left out, so that 51 and 22 galaxies remain. This assumes that the fraction of real
lines is the same in the 45 galaxies as in the remaining ones.

\begin{table}[htbp]
\centering
\caption{Median properties of the galaxies with $\lmbh\leq6$ and widths of at least
700\kms\ with and without an SDSS spectrum. The \ha\ values are those of the catalogue; fluxes
are in units of $10^{-17}$\,erg\,s$^{-1}$\,cm$^{-2}$.}
\label{tab:s6}
\small
\begin{tabular}{lcc}
\toprule
Property & Tested & Not tested \\
\midrule
Number of galaxies & 118 & 368 \\
Redshift & 0.063 & 0.113 \\
$\log(\mstar/\msun)$ & 9.98 & 10.03 \\
Narrow \ha\ flux & 387 & 161 \\
Broad \ha\ flux & 136 & 72 \\
Flux ratio, broad to narrow & 0.32 & 0.59 \\
FWHM of the broad line (km\,s$^{-1}$) & 1026 & 883 \\
S/N of the broad line & 44 & 27 \\
$\log$ luminosity of the broad line (erg\,s$^{-1}$) & 40.10 & 40.46 \\
$\lmbh$ & 5.78 & 5.82 \\
\bottomrule
\end{tabular}
\end{table}

\section{Selection of the comparison groups}
\label{sec:s9}

\emph{Starburst galaxies.} Galaxies classified as starburst in SDSS DR17 at redshifts of
0.16--0.38, with a DESI DR1 spectrum of the main survey and a probability of a broad line below
50 per cent in the EmFit measurements of DESI DR1. Of the 60 with the brightest narrow
\ha\ line, 30 were drawn at random.

\emph{Matched massive AGN.} Galaxies of the broad-line catalogue with
$10<\log(\mstar/\msun)<11.5$ and $z<0.45$. For each dwarf galaxy, the nearest one of the same
narrow-line class was taken in the space of redshift (in units of 0.02), broad-line S/N
(0.10\,dex) and FWHM (0.08\,dex), without using a galaxy twice. An SDSS spectrum and a distance
below 4 in this space were also required; for nine of the 63 dwarfs, no such galaxy was found.
The median redshifts of the matched dwarfs and of the massive galaxies are 0.092 and 0.101, the
median S/N 56 and 54, and the median widths 1310 and 1346\kms. In 52 pairs both galaxies have a
usable older spectrum. The main test detects a broad line at both dates in 39 of the massive
galaxies and in 30 of the dwarfs (McNemar's test, $p=0.06$), and the forbidden-line test in 26
and 27 ($p=1.0$). In the DESI spectra alone, the numbers are 45 and 32 in the main test
($p=0.004$) and 36 and 35 in the forbidden-line test with the lower limits of the main test
($p=1.0$). In this comparison, an influence of the host galaxy is observed only in the main
test. The matched pairs are given in Table~\ref{tab:groups}.

\emph{Dwarfs without a published broad line.} AGN and composite galaxies with
$\mstar\leq10^{9.5}$\,\msun\ of the same census that are not in the broad-line catalogue,
matched to the dwarfs in redshift (0.02), narrow \ha\ flux (0.12\,dex) and \oiii\ flux
(0.12\,dex).

\emph{Star-forming ratios.} Galaxies with $\mstar\leq10^{9.5}$\,\msun, narrow-line ratios of
star formation, an SDSS spectrum, and a broad \ha\ line in the EmFit measurements with a
probability of at least 80 per cent, an amplitude of at least twice the noise and an FWHM of
1000--10\,000\kms.

\clearpage
\section{Catalogue of the results}
\label{sec:cat}

Table~\ref{tab:all} lists the 424 galaxies of the sample and Table~\ref{tab:groups} the 185
galaxies of the four comparison groups, with the results of the two tests for each spectrum. The
percentages of detections in Table~\ref{tab:results} can be calculated from these two tables.
The limits in mass were applied to the masses before rounding, and J112626+025557
($\lmbh=6.001$) belongs to the range 6--6.5.

The ancillary files \texttt{two\_epoch\_results.csv} (424 galaxies) and
\texttt{comparison\_groups\_results.csv} (185 galaxies) contain the same galaxies with all the
columns, i.e. the identifiers and dates of the spectra and all the results of the fits with the
BIC values of the models, and for the sample also the published values and the sensitivities.
The columns are described in \texttt{README\_tables.txt}.

{\scriptsize
\setlength{\tabcolsep}{5.5pt}
\setlength{\LTcapwidth}{\textwidth}
\begin{longtable}{lcccccccccc}
\caption{Results for the 424 galaxies of the sample. The columns are those of Table~\ref{tab:sample}: name, redshift, published stellar and black hole masses, published FWHM and flux ratio (broad to narrow) of the \ha\ line, time between the two spectra in the rest frame, and results of the two tests for the DESI and the SDSS spectrum (Y: broad line; N: no broad line; I: inconclusive). A dash marks an older spectrum which is not usable.}
\label{tab:all}\\
\toprule
Name & $z$ & $\log\mstar$ & $\log\mbh$ & FWHM & Ratio & $\Delta t$ & \multicolumn{2}{c}{Main test} & \multicolumn{2}{c}{Forbidden-line test} \\
(J2000) & & (\msun) & (\msun) & (km\,s$^{-1}$) & & (yr) & DESI & SDSS & DESI & SDSS \\
\midrule
\endfirsthead
\multicolumn{11}{l}{\textbf{Table~\thetable}, continued.}\\
\toprule
Name & $z$ & $\log\mstar$ & $\log\mbh$ & FWHM & Ratio & $\Delta t$ & \multicolumn{2}{c}{Main test} & \multicolumn{2}{c}{Forbidden-line test} \\
(J2000) & & (\msun) & (\msun) & (km\,s$^{-1}$) & & (yr) & DESI & SDSS & DESI & SDSS \\
\midrule
\endhead
\bottomrule
\endfoot
J000451+000840 & 0.1869 & 10.23 & 6.45 & 1472 & 2.32 & 16.8 & Y & Y & Y & Y \\
J001705+071820 & 0.3185 & 11.20 & 8.29 & 4846 & 5.20 & 2.2 & Y & Y & Y & Y \\
J002459$-$090027 & 0.1926 & 9.35 & 7.11 & 1925 & 2.82 & 16.9 & Y & Y & Y & Y \\
J004252+002730 & 0.1956 & 9.46 & 6.61 & 1311 & 2.19 & 9.9 & Y & Y & Y & Y \\
J004735+202523 & 0.1032 & 10.63 & 7.44 & 4185 & 6.88 & 6.5 & Y & Y & Y & Y \\
J004842+184301 & 0.1180 & 10.99 & 7.42 & 3354 & 20.05 & 6.4 & Y & Y & Y & Y \\
J005440+080846 & 0.3957 & 10.00 & 8.05 & 3470 & 1.42 & 2.2 & Y & Y & Y & Y \\
J005528+003452 & 0.0421 & 9.67 & 6.10 & 1629 & 0.63 & 19.1 & Y & N & Y & N \\
J005615$-$001123 & 0.1758 & 9.80 & 7.06 & 2318 & 15.08 & 16.8 & Y & Y & Y & I \\
J005918+313053 & 0.4474 & 10.62 & 7.99 & 3465 & 4.34 & 2.1 & Y & Y & Y & Y \\
J010626+003916 & 0.0937 & 10.17 & 6.84 & 2398 & 2.30 & 19.4 & Y & Y & Y & Y \\
J011012$-$092638 & 0.3910 & 10.46 & 8.11 & 3691 & 7.31 & 14.5 & Y & Y & Y & I \\
J011645+152531 & 0.1174 & 10.64 & 7.02 & 2195 & 2.04 & 18.8 & Y & Y & Y & Y \\
J011929$-$000839 & 0.0906 & 9.95 & 6.69 & 1385 & 2.26 & 19.4 & Y & Y & Y & Y \\
J012701$-$012950 & 0.2350 & 9.57 & 7.08 & 1646 & 5.49 & 5.8 & Y & Y & Y & Y \\
J012939$-$024824 & 0.4226 & 9.94 & 8.22 & 4559 & 2.31 & 3.4 & Y & Y & Y & Y \\
J013058$-$053955 & 0.3944 & 9.48 & 6.98 & 1601 & 1.29 & 5.8 & Y & Y & Y & Y \\
J013256+004326 & 0.2385 & 10.85 & 7.13 & 1858 & 7.28 & 17.0 & Y & Y & Y & Y \\
J013735+070631 & 0.1762 & 9.36 & 6.89 & 1313 & 11.03 & 2.5 & Y & Y & Y & Y \\
J013826+002956 & 0.2758 & 10.78 & 7.90 & 4837 & 12.61 & 9.4 & Y & Y & Y & Y \\
J014200+252448 & 0.3974 & 11.04 & 8.05 & 4283 & 3.95 & 4.3 & Y & Y & Y & Y \\
J014208+001721 & 0.1665 & 10.14 & 6.99 & 2028 & 11.83 & 16.1 & Y & Y & N & Y \\
J014423+064920 & 0.0779 & 10.86 & 6.35 & 1807 & 3.56 & 10.0 & Y & Y & Y & Y \\
J014437$-$001050 & 0.1722 & 9.80 & 5.90 & 1023 & 0.10 & 5.1 & N & N & N & N \\
J014810+000049 & 0.3717 & 11.37 & 8.08 & 5168 & 5.91 & 13.3 & Y & Y & Y & Y \\
J014946+044008 & 0.1024 & 11.12 & 6.76 & 2075 & 3.09 & 10.1 & Y & Y & Y & Y \\
J015034+132845 & 0.3820 & 9.86 & 6.88 & 1556 & 2.35 & 2.1 & Y & Y & Y & Y \\
J015547+093057 & 0.4237 & 10.47 & 8.28 & 5509 & 2.25 & 2.0 & Y & Y & Y & Y \\
J020205+000804 & 0.1062 & 10.01 & 7.49 & 3919 & 7.97 & 14.2 & Y & Y & Y & Y \\
J020427$-$043739 & 0.2121 & 9.25 & 7.29 & 2885 & 7.60 & 6.5 & Y & Y & Y & Y \\
J021054+310347 & 0.3411 & 10.54 & 8.13 & 3828 & 3.16 & 3.0 & Y & Y & Y & Y \\
J021119$-$054409 & 0.0425 & 10.14 & 5.76 & 1109 & 0.49 & 6.8 & Y & Y & N & N \\
J021348+125951 & 0.2190 & 10.16 & 5.94 & 723 & 1.02 & 17.1 & Y & Y & Y & N \\
J022505+000540 & 0.2136 & 10.44 & 7.33 & 2378 & 4.25 & 16.6 & Y & Y & Y & Y \\
J023042$-$011105 & 0.2329 & 10.82 & 7.94 & 4188 & 4.14 & 17.3 & Y & Y & Y & Y \\
J023140$-$011003 & 0.0544 & 10.43 & 6.49 & 2286 & 1.74 & 19.9 & Y & N & Y & Y \\
J023351+010813 & 0.0223 & 10.42 & 6.45 & 2168 & 1.69 & 20.6 & Y & Y & Y & Y \\
J024703$-$003533 & 0.0422 & 10.57 & 5.88 & 1488 & 0.46 & 20.0 & N & N & N & N \\
J024912$-$081525 & 0.0296 & 9.88 & 5.43 & 806 & 3.68 & 20.2 & N & Y & Y & Y \\
J030930$-$001729 & 0.3581 & 9.74 & 7.17 & 2457 & 1.87 & 14.7 & Y & N & Y & I \\
J031715+010358 & 0.2978 & 10.40 & 7.95 & 4022 & 3.69 & 15.6 & Y & Y & Y & Y \\
J032440$-$004053 & 0.0390 & 10.55 & 5.88 & 1175 & 1.06 & 20.1 & Y & Y & Y & Y \\
J032519$-$004102 & 0.1179 & 10.28 & 5.74 & 962 & 0.32 & 18.9 & N & N & Y & N \\
J032838$-$000341 & 0.3037 & 11.61 & 8.05 & 3686 & 2.39 & 13.8 & Y & Y & Y & Y \\
J033427$-$075021 & 0.2881 & 11.74 & 7.27 & 2235 & 1.89 & 10.7 & Y & N & Y & N \\
J035935$-$064218 & 0.2119 & 10.63 & 7.11 & 1868 & 2.18 & 17.4 & Y & Y & Y & I \\
J040226$-$062902 & 0.1966 & 10.85 & 7.93 & 3891 & 3.48 & 17.6 & Y & Y & Y & Y \\
J040608$-$063949 & 0.0884 & 10.42 & 5.56 & 921 & 0.69 & 19.2 & N & Y & I & Y \\
J071902+410916 & 0.0274 & 10.56 & 7.76 & 8311 & 8.51 & 11.5 & Y & Y & Y & Y \\
J073502+324919 & 0.0156 & 10.64 & 5.68 & 1336 & 1.42 & 20.4 & Y & N & Y & I \\
J073521+375202 & 0.0966 & 10.59 & 7.75 & 5966 & 5.02 & 19.3 & Y & Y & Y & Y \\
J074045+331018 & 0.2548 & 9.22 & 6.45 & 1083 & 3.34 & 3.2 & Y & Y & Y & N \\
J074104+441910 & 0.1486 & 10.24 & 6.06 & 990 & 0.46 & 15.6 & Y & Y & Y & Y \\
J074240+354024 & 0.2206 & 9.87 & 8.39 & 5221 & 7.34 & 3.9 & Y & Y & Y & Y \\
J074345+480813 & 0.0181 & 9.62 & 5.47 & 953 & 1.22 & 16.7 & Y & Y & Y & Y \\
J074423+243046 & 0.1167 & 10.59 & 6.18 & 1447 & 1.52 & 17.9 & Y & Y & I & Y \\
J074434+374839 & 0.0978 & 10.59 & 6.24 & 1847 & 0.53 & 19.0 & Y & Y & N & N \\
J074831+254437 & 0.3764 & 9.45 & 7.54 & 2580 & 11.76 & 7.8 & Y & Y & Y & Y \\
J074831+464455 & 0.0891 & 9.33 & 6.32 & 1159 & 7.10 & 16.5 & Y & Y & Y & Y \\
J075621+324846 & 0.2766 & 9.37 & 7.09 & 1639 & 3.91 & 3.7 & Y & Y & Y & Y \\
J075903+384226 & 0.2184 & 9.35 & 7.25 & 2244 & 7.58 & 3.9 & Y & Y & Y & Y \\
J080359+095846 & 0.0339 & 9.61 & 5.18 & 814 & 0.27 & 14.4 & N & N & I & Y \\
J080910+110619 & 0.0530 & 10.27 & 6.28 & 1341 & 3.02 & 14.2 & Y & Y & Y & Y \\
J081048+422040 & 0.0624 & 10.08 & 6.21 & 1379 & 0.58 & 18.9 & N & N & Y & Y \\
J081144+121944 & 0.2773 & 10.37 & 8.25 & 5108 & 1.40 & 11.8 & Y & Y & Y & Y \\
J081240+071528 & 0.0852 & 11.15 & 8.06 & 6094 & 9.12 & 16.4 & Y & N & Y & I \\
J081251+315017 & 0.2089 & 10.57 & 7.90 & 4505 & 12.40 & 15.7 & Y & Y & Y & Y \\
J081418+191500 & 0.1611 & 10.84 & 7.22 & 2420 & 1.64 & 14.6 & Y & Y & Y & Y \\
J081456+532533 & 0.1202 & 10.12 & 8.11 & 4792 & 1.40 & 15.4 & Y & Y & Y & Y \\
J081523+092803 & 0.1797 & 10.93 & 7.19 & 1966 & 1.98 & 12.6 & Y & Y & Y & Y \\
J081904+300058 & 0.2541 & 10.15 & 7.19 & 2047 & 7.27 & 8.7 & Y & Y & Y & Y \\
J081955+152523 & 0.0950 & 10.37 & 6.10 & 1461 & 1.19 & 14.6 & Y & Y & Y & Y \\
J082320+074020 & 0.0647 & 10.69 & 7.36 & 4316 & 14.45 & 16.8 & Y & N & Y & Y \\
J082601+080809 & 0.0651 & 9.48 & 5.75 & 924 & 0.39 & 16.9 & N & Y & Y & N \\
J082618+275024 & 0.0201 & 10.80 & 5.93 & 1774 & 0.80 & 17.8 & Y & Y & Y & I \\
J083151+590551 & 0.1442 & 10.62 & 7.06 & 1850 & 4.79 & 12.3 & Y & Y & Y & Y \\
J083346+062026 & 0.1096 & 10.05 & 5.98 & 839 & 2.73 & 16.5 & Y & Y & Y & I \\
J083349+340622 & 0.0620 & 9.81 & 5.71 & 1145 & 0.16 & 17.9 & N & N & Y & I \\
J083811+003822 & 0.2006 & 10.18 & 7.12 & 2420 & 5.24 & 1.3 & Y & Y & Y & Y \\
J084451+232919 & 0.1270 & 9.14 & 6.77 & 1320 & 9.28 & 14.3 & Y & Y & Y & Y \\
J085751$-$012422 & 0.3305 & 9.98 & 7.49 & 2402 & 2.30 & 1.4 & Y & Y & Y & Y \\
J085835+013149 & 0.1072 & 11.18 & 7.32 & 2459 & 4.32 & 18.9 & Y & Y & Y & Y \\
J085949+050339 & 0.0125 & 9.69 & 4.99 & 848 & 0.14 & 18.9 & Y & N & Y & Y \\
J090012+450514 & 0.0879 & 10.88 & 7.06 & 2828 & 0.70 & 17.4 & Y & N & Y & Y \\
J090307+021152 & 0.3294 & 11.51 & 7.76 & 3354 & 1.72 & 15.7 & Y & N & N & I \\
J090337+463951 & 0.0390 & 9.41 & 5.55 & 801 & 0.31 & 18.4 & N & N & Y & N \\
J090838+323534 & 0.0143 & 10.26 & 6.69 & 2460 & 4.81 & 17.7 & Y & Y & Y & Y \\
J091045+480339 & 0.1057 & 9.76 & 6.40 & 1316 & 1.25 & 17.3 & Y & Y & Y & Y \\
J091142+382038 & 0.2813 & 10.96 & 8.15 & 5701 & 7.28 & 14.7 & Y & Y & Y & Y \\
J091738+333939 & 0.1729 & 9.29 & 6.01 & 872 & 1.31 & 11.0 & Y & Y & Y & Y \\
J091911$-$000450 & 0.4048 & 11.07 & 7.70 & 2045 & 7.17 & 1.3 & Y & Y & Y & Y \\
J091958+371128 & 0.0075 & 9.77 & 5.41 & 1866 & 0.61 & 17.8 & Y & N & Y & N \\
J092207+573129 & 0.2627 & 8.92 & 6.30 & 1338 & 0.60 & 5.0 & N & N & N & I \\
J092317+420200 & 0.2386 & 10.59 & 7.70 & 3573 & 4.05 & 15.2 & Y & Y & Y & Y \\
J092635$-$002603 & 0.0711 & 9.59 & 6.40 & 1448 & 0.88 & 19.2 & N & N & N & N \\
J092900+480028 & 0.0785 & 10.21 & 6.12 & 1535 & 0.51 & 17.5 & N & N & N & I \\
J093021+003451 & 0.2530 & 11.20 & 7.12 & 2217 & 1.35 & 16.5 & Y & N & N & I \\
J093123+051345 & 0.0858 & 10.87 & 7.93 & 5612 & 2.87 & 17.4 & Y & Y & Y & Y \\
J093232+390901 & 0.1045 & 10.21 & 6.21 & 1596 & 6.10 & 16.9 & Y & Y & Y & Y \\
J093338+492723 & 0.0876 & 10.22 & 6.28 & 1816 & 0.46 & 17.5 & N & N & N & N \\
J093703+361537 & 0.1800 & 10.17 & 7.77 & 2741 & 4.42 & 15.2 & Y & Y & Y & Y \\
J093728+053750 & 0.3554 & 11.15 & 8.29 & 5303 & 6.59 & 14.1 & Y & Y & Y & Y \\
J093836+383613 & 0.1510 & 9.54 & 6.42 & 1602 & 4.38 & 16.4 & Y & Y & I & I \\
J094704+423116 & 0.0177 & 9.97 & 4.85 & 848 & 0.11 & 18.4 & N & N & N & N \\
J094934+380958 & 0.1960 & 10.63 & 7.11 & 1920 & 3.76 & 15.5 & Y & Y & Y & Y \\
J094944+443954 & 0.1954 & 9.49 & 6.72 & 1299 & 9.46 & 5.9 & Y & Y & Y & Y \\
J095109+000035 & 0.1328 & 10.77 & 6.48 & 1603 & 0.90 & 19.2 & Y & N & N & I \\
J095630$-$003438 & 0.2698 & 9.27 & 7.38 & 2093 & 5.58 & 17.1 & Y & Y & Y & Y \\
J095914+125916 & 0.0343 & 9.69 & 6.03 & 1216 & 0.55 & 17.5 & N & N & Y & Y \\
J100356+004859 & 0.0462 & 9.98 & 6.00 & 1378 & 0.14 & 19.4 & N & N & Y & Y \\
J100623+095403 & 0.0604 & 10.23 & 5.98 & 1395 & 1.46 & 16.9 & Y & Y & Y & Y \\
J100942+005406 & 0.3364 & 9.42 & 7.02 & 1417 & 5.33 & 15.7 & Y & Y & Y & Y \\
J101008+023648 & 0.0950 & 10.32 & 5.93 & 1247 & 0.36 & 19.2 & N & N & N & I \\
J101237+111130 & 0.2087 & 9.64 & 7.20 & 1875 & 2.50 & 14.9 & Y & Y & Y & Y \\
J101259+295042 & 0.0949 & 9.73 & 5.73 & 815 & 0.41 & 15.5 & N & N & Y & I \\
J101425+031434 & 0.3122 & 11.57 & 8.49 & 4893 & 1.46 & 8.4 & Y & Y & Y & Y \\
J101640+025125 & 0.0482 & 10.39 & 7.15 & 3617 & 4.12 & 19.9 & Y & Y & Y & Y \\
J101732+011733 & 0.0707 & 10.63 & 6.23 & 1661 & 0.35 & 19.3 & N & N & N & N \\
J102103+034610 & 0.0949 & 10.38 & 5.69 & 958 & 1.33 & 18.3 & Y & Y & Y & Y \\
J102415+025327 & 0.0586 & 10.49 & 6.20 & 1651 & 0.95 & 18.7 & Y & N & N & N \\
J102448+113247 & 0.0993 & 10.61 & 7.35 & 3275 & 4.79 & 16.6 & Y & Y & Y & Y \\
J102841+490418 & 0.0430 & 10.68 & 7.13 & 2702 & 4.94 & 19.3 & Y & Y & Y & Y \\
J102955+244523 & 0.2209 & 10.10 & 8.16 & 4428 & 7.45 & 3.3 & Y & Y & Y & Y \\
J103135+002831 & 0.0287 & 10.91 & 6.34 & 2137 & 0.96 & 20.5 & Y & Y & Y & Y \\
J103336+573106 & 0.2958 & 10.95 & 6.82 & 1541 & 0.70 & 6.2 & N & N & Y & Y \\
J103339+285903 & 0.0549 & 10.31 & 5.85 & 1391 & 0.26 & 15.1 & Y & N & N & N \\
J103342+392926 & 0.0681 & 10.58 & 6.46 & 1571 & 1.28 & 17.1 & Y & Y & Y & I \\
J103446+025020 & 0.1277 & 10.74 & 6.28 & 1513 & 0.79 & 17.9 & Y & Y & N & I \\
J103928+562058 & 0.0750 & 9.36 & 6.62 & 1683 & 5.17 & 18.3 & Y & Y & Y & Y \\
J104326+110524 & 0.0476 & 9.22 & 8.08 & 4996 & 8.60 & 16.8 & Y & Y & Y & Y \\
J104350+064546 & 0.0275 & 9.61 & 5.77 & 1005 & 0.48 & 18.7 & N & Y & Y & N \\
J104403+282628 & 0.1629 & 9.01 & 6.47 & 1128 & 0.62 & 13.8 & N & N & Y & N \\
J104417+003723 & 0.1945 & 10.32 & 7.45 & 2628 & 4.80 & 17.7 & Y & Y & Y & Y \\
J104417+014807 & 0.0583 & 9.69 & 5.88 & 1062 & 0.21 & 19.5 & Y & Y & Y & Y \\
J104852+500211 & 0.0230 & 9.75 & 5.54 & 1031 & 0.21 & 19.6 & N & Y & Y & N \\
J105043+395858 & 0.1293 & 10.55 & 6.50 & 1834 & 1.15 & 16.2 & Y & Y & N & I \\
J105056+084642 & 0.0645 & 9.82 & 5.50 & 944 & 0.23 & 13.0 & N & N & N & N \\
J105111+373318 & 0.1251 & 10.31 & 7.49 & 3480 & 4.94 & 15.1 & Y & Y & Y & Y \\
J105150+332555 & 0.0787 & 9.12 & 5.85 & 842 & 0.44 & 15.7 & N & N & Y & N \\
J105628+324245 & 0.3917 & 9.84 & 6.99 & 1358 & 3.84 & 5.8 & Y & Y & Y & Y \\
J105706$-$004145 & 0.1880 & 11.51 & 8.04 & 4406 & 1.05 & 17.8 & Y & Y & Y & Y \\
J110027+034047 & 0.0916 & 10.54 & 6.17 & 1489 & 0.70 & 18.4 & N & N & N & N \\
J110243+385152 & 0.1185 & 9.66 & 6.64 & 1296 & 1.60 & 15.0 & Y & Y & Y & Y \\
J110728+010513 & 0.0673 & 9.24 & 5.79 & 1086 & 0.17 & 19.8 & N & N & N & N \\
J110917+311352 & 0.1108 & 10.51 & 7.01 & 2737 & 10.96 & 15.2 & Y & Y & Y & Y \\
J111009+014802 & 0.1011 & 10.07 & 6.34 & 1229 & 1.15 & 18.0 & Y & Y & Y & Y \\
J111022+432209 & 0.2565 & 10.32 & 7.29 & 2021 & 7.47 & 14.3 & Y & Y & Y & Y \\
J111350+550338 & 0.0706 & 10.43 & 6.40 & 1820 & 3.43 & 17.6 & Y & Y & I & Y \\
J111454+470217 & 0.0987 & 10.57 & 5.70 & 1026 & 0.32 & 16.4 & N & N & Y & Y \\
J111642+513220 & 0.1123 & 10.85 & 6.34 & 1610 & 1.22 & 16.9 & N & Y & I & Y \\
J111847$-$015930 & 0.1759 & 9.39 & 5.81 & 715 & 1.89 & 10.3 & Y & Y & Y & Y \\
J111914+035751 & 0.0399 & 9.86 & 5.50 & 714 & 0.18 & 19.1 & N & N & Y & N \\
J111926+031205 & 0.0236 & 10.12 & 5.69 & 1454 & 0.59 & 18.9 & Y & N & N & N \\
J111927+042105 & 0.0501 & 10.27 & 6.06 & 1885 & 2.36 & 19.1 & Y & N & Y & I \\
J112626+025557 & 0.0499 & 10.68 & 6.00 & 1706 & 0.77 & 20.1 & Y & Y & N & I \\
J112703+435236 & 0.0957 & 9.08 & 5.82 & 915 & 0.32 & 16.4 & N & N & Y & N \\
J112816+005328 & 0.0399 & 10.55 & 5.85 & 1412 & 0.46 & 21.1 & Y & N & N & I \\
J113158+511818 & 0.1119 & 10.19 & 6.23 & 1555 & 0.32 & 17.1 & N & Y & N & N \\
J113420+001856 & 0.0292 & 10.29 & 6.19 & 1872 & 1.08 & 21.2 & Y & Y & Y & Y \\
J113701+664221 & 0.1004 & 9.91 & 5.59 & 724 & 0.21 & 19.2 & N & N & Y & I \\
J114119$-$025059 & 0.2455 & 10.71 & 7.69 & 3704 & 8.29 & 16.1 & Y & Y & Y & Y \\
J114335$-$002942 & 0.1719 & 10.21 & 8.93 & 8261 & 18.37 & 17.8 & N & N & Y & Y \\
J114731+544731 & 0.1510 & 10.99 & 7.24 & 3027 & 1.73 & 16.6 & Y & Y & Y & I \\
J114840$-$001710 & 0.0473 & 10.91 & 6.28 & 1865 & 1.75 & 20.1 & Y & Y & Y & I \\
J114959+041726 & 0.0395 & 9.72 & 5.21 & 873 & 0.10 & 19.3 & Y & N & Y & N \\
J115053+654646 & 0.0566 & 10.36 & 6.11 & 1782 & 0.31 & 18.9 & Y & Y & Y & I \\
J115245+443116 & 0.4209 & 10.21 & 8.08 & 3028 & 5.68 & 12.6 & Y & -- & Y & -- \\
J115250+542150 & 0.0508 & 10.11 & 5.85 & 1403 & 0.30 & 17.0 & N & N & Y & N \\
J115537$-$004614 & 0.0646 & 10.78 & 6.40 & 1584 & 0.31 & 19.0 & N & Y & Y & Y \\
J115734+562509 & 0.0521 & 9.34 & 5.92 & 1092 & 0.10 & 17.0 & N & N & Y & N \\
J115856+675332 & 0.1159 & 9.97 & 6.39 & 1702 & 0.42 & 18.2 & Y & Y & N & N \\
J120303+565500 & 0.0192 & 9.16 & 5.06 & 809 & 0.21 & 16.8 & N & N & Y & N \\
J120422$-$012203 & 0.0837 & 9.33 & 7.61 & 3485 & 7.80 & 18.4 & Y & Y & Y & Y \\
J120608+343657 & 0.1476 & 10.57 & 7.37 & 2597 & 4.14 & 14.7 & Y & Y & Y & Y \\
J120804+552427 & 0.0513 & 10.21 & 5.69 & 1137 & 0.24 & 18.3 & N & N & Y & Y \\
J121027+383310 & 0.2639 & 10.62 & 7.49 & 2603 & 6.29 & 13.4 & Y & Y & Y & Y \\
J121028+390820 & 0.2652 & 10.40 & 6.94 & 1719 & 5.13 & 4.9 & Y & Y & Y & Y \\
J121035+002819 & 0.0975 & 10.26 & 5.93 & 1117 & 0.64 & 18.2 & N & N & Y & N \\
J121358$-$014307 & 0.0999 & 10.35 & 5.87 & 1314 & 0.27 & 17.1 & Y & Y & Y & N \\
J121500+050051 & 0.0786 & 9.72 & 8.20 & 6720 & 1.23 & 18.5 & Y & Y & Y & Y \\
J121641+565000 & 0.1090 & 9.74 & 6.10 & 1319 & 0.23 & 16.1 & Y & N & Y & N \\
J121731+521437 & 0.3370 & 10.32 & 7.51 & 2922 & 3.47 & 6.7 & Y & N & I & Y \\
J121828+011448 & 0.1174 & 9.54 & 5.87 & 931 & 0.25 & 18.9 & N & Y & N & N \\
J121839+470627 & 0.0940 & 10.13 & 6.22 & 1004 & 0.54 & 16.5 & N & Y & Y & Y \\
J122524+490139 & 0.3278 & 10.92 & 8.34 & 5899 & 10.69 & 14.5 & Y & Y & Y & Y \\
J122708+312343 & 0.0576 & 9.97 & 5.67 & 901 & 2.61 & 15.2 & N & N & Y & Y \\
J122711+630646 & 0.0781 & 9.35 & 5.90 & 992 & 1.27 & 18.3 & Y & Y & Y & Y \\
J122729$-$020927 & 0.0930 & 10.38 & 6.63 & 1534 & 1.56 & 19.1 & N & Y & Y & Y \\
J122738+400937 & 0.0370 & 10.04 & 5.99 & 1197 & 0.15 & 16.4 & N & Y & Y & Y \\
J122739+041932 & 0.1801 & 11.20 & 8.54 & 5889 & 3.19 & 12.0 & Y & Y & Y & Y \\
J123015+030254 & 0.1380 & 11.11 & 8.35 & 5288 & 7.50 & 17.8 & Y & Y & Y & Y \\
J123231+394124 & 0.2203 & 11.19 & 6.86 & 1578 & 4.76 & 14.0 & N & N & Y & I \\
J123235+060309 & 0.0840 & 9.50 & 7.42 & 2693 & 12.23 & 18.6 & Y & Y & Y & Y \\
J123245+353902 & 0.2253 & 9.80 & 8.16 & 4071 & 3.04 & 10.5 & Y & Y & Y & Y \\
J123455+153356 & 0.0461 & 10.87 & 6.94 & 1981 & 2.96 & 16.1 & Y & Y & Y & Y \\
J123542+514239 & 0.1243 & 10.61 & 7.02 & 2132 & 5.49 & 17.8 & Y & Y & Y & Y \\
J123840$-$000744 & 0.2046 & 9.15 & 6.64 & 1339 & 0.29 & 9.2 & N & N & Y & Y \\
J123932+095054 & 0.2209 & 10.21 & 7.70 & 3190 & 1.18 & 15.5 & Y & Y & Y & Y \\
J124040+612454 & 0.2000 & 9.35 & 6.50 & 1654 & 0.44 & 6.0 & N & Y & N & N \\
J124541$-$020805 & 0.0485 & 10.65 & 5.87 & 1565 & 1.16 & 20.0 & Y & N & Y & I \\
J124659+215345 & 0.1257 & 10.04 & 6.18 & 1394 & 0.16 & 12.5 & N & N & N & N \\
J125025+001955 & 0.0949 & 10.37 & 5.65 & 740 & 0.27 & 20.2 & N & N & Y & N \\
J125055$-$015556 & 0.0815 & 9.51 & 6.31 & 1422 & 0.42 & 19.3 & Y & Y & Y & Y \\
J125344+243422 & 0.0702 & 9.69 & 5.74 & 778 & 0.28 & 12.4 & N & Y & Y & Y \\
J125851+235526 & 0.0752 & 10.86 & 8.12 & 8506 & 2.23 & 8.3 & N & Y & Y & Y \\
J125925$-$021454 & 0.0475 & 10.36 & 6.18 & 1696 & 0.61 & 20.7 & Y & Y & Y & N \\
J125935+080248 & 0.0830 & 9.77 & 6.18 & 1438 & 0.16 & 13.8 & N & N & Y & Y \\
J130040+523215 & 0.0543 & 10.56 & 6.58 & 1515 & 1.13 & 18.8 & Y & Y & Y & I \\
J130053+022312 & 0.0671 & 10.09 & 5.82 & 1299 & 0.18 & 19.7 & Y & N & N & I \\
J130249+025334 & 0.0705 & 10.31 & 5.71 & 1102 & 0.24 & 19.6 & N & N & Y & Y \\
J130430+553126 & 0.2739 & 10.66 & 7.29 & 2636 & 3.30 & 7.0 & Y & N & N & I \\
J130509$-$033209 & 0.0839 & 9.27 & 8.11 & 6587 & 3.85 & 20.0 & Y & Y & Y & Y \\
J130531+065226 & 0.2847 & 10.92 & 8.12 & 5391 & 6.32 & 11.1 & Y & Y & Y & Y \\
J130724+085144 & 0.0891 & 8.90 & 5.97 & 1415 & 0.33 & 14.7 & N & N & Y & N \\
J131147+082912 & 0.2157 & 10.49 & 6.83 & 1626 & 2.69 & 11.7 & Y & Y & Y & N \\
J131218+075136 & 0.1690 & 10.59 & 6.92 & 1805 & 2.39 & 12.2 & Y & Y & I & Y \\
J131417+414614 & 0.0741 & 10.22 & 6.34 & 1424 & 2.47 & 16.8 & Y & -- & Y & -- \\
J131428+054307 & 0.1637 & 10.81 & 7.76 & 3466 & 7.04 & 17.4 & Y & Y & Y & Y \\
J131504+564415 & 0.3645 & 10.49 & 6.62 & 1163 & 2.06 & 2.4 & Y & Y & Y & Y \\
J131530+391046 & 0.2093 & 10.52 & 7.88 & 3928 & 12.67 & 14.1 & Y & Y & Y & Y \\
J131617$-$021059 & 0.1148 & 10.22 & 6.60 & 1664 & 1.59 & 18.8 & Y & Y & Y & N \\
J131659+035319 & 0.0454 & 9.29 & 5.80 & 1322 & 0.17 & 19.2 & N & N & Y & Y \\
J131711+404308 & 0.0737 & 10.62 & 6.70 & 2180 & 1.48 & 16.8 & Y & Y & Y & Y \\
J131904+581634 & 0.1517 & 10.09 & 5.87 & 752 & 3.00 & 6.9 & Y & Y & N & Y \\
J132101$-$030943 & 0.0865 & 10.31 & 5.63 & 880 & 1.00 & 19.3 & Y & Y & I & I \\
J132209+331005 & 0.0373 & 9.81 & 5.91 & 1345 & 0.77 & 16.0 & N & N & I & N \\
J132224$-$011620 & 0.1022 & 10.29 & 6.35 & 1439 & 4.25 & 19.1 & Y & Y & Y & Y \\
J132224$-$031207 & 0.0859 & 10.54 & 7.03 & 2713 & 2.45 & 20.2 & Y & Y & Y & Y \\
J132305$-$000920 & 0.1128 & 10.69 & 5.77 & 809 & 1.84 & 18.8 & Y & Y & Y & Y \\
J132343$-$012621 & 0.0773 & 9.72 & 5.96 & 1299 & 0.24 & 19.5 & Y & N & Y & N \\
J132400+072927 & 0.2174 & 10.65 & 7.59 & 2924 & 1.62 & 13.6 & Y & Y & Y & Y \\
J132428+044629 & 0.0214 & 9.87 & 5.57 & 1116 & 1.34 & 18.8 & N & Y & I & Y \\
J132548+362357 & 0.3103 & 9.97 & 6.27 & 1088 & 0.38 & 3.8 & N & Y & N & I \\
J132625$-$002148 & 0.1893 & 10.76 & 6.68 & 1615 & 0.82 & 17.1 & N & N & Y & N \\
J132650+312529 & 0.3232 & 10.84 & 7.42 & 2554 & 2.98 & 6.9 & Y & Y & Y & Y \\
J132757+362624 & 0.0680 & 9.35 & 6.19 & 1603 & 0.33 & 14.0 & Y & Y & N & N \\
J132856+170329 & 0.0747 & 9.81 & 5.98 & 1410 & 1.20 & 13.3 & N & N & I & I \\
J133031$-$003613 & 0.0542 & 10.15 & 6.21 & 1338 & 0.41 & 20.7 & N & N & N & N \\
J133346+502847 & 0.2758 & 10.52 & 7.04 & 1677 & 5.76 & 4.9 & Y & Y & Y & Y \\
J133529$-$021459 & 0.1118 & 9.54 & 6.44 & 985 & 5.21 & 17.8 & Y & Y & Y & Y \\
J133930+211952 & 0.2413 & 10.67 & 7.85 & 3281 & 4.74 & 12.0 & Y & Y & Y & Y \\
J134244+325023 & 0.0807 & 9.49 & 5.77 & 954 & 0.69 & 15.5 & Y & Y & Y & N \\
J134300+360956 & 0.0239 & 9.77 & 6.58 & 2106 & 9.35 & 15.6 & Y & Y & Y & Y \\
J134302+445018 & 0.0628 & 10.89 & 7.65 & 4202 & 10.24 & 17.1 & Y & Y & Y & Y \\
J134310+030821 & 0.1999 & 10.49 & 6.00 & 801 & 1.14 & 17.4 & Y & Y & Y & I \\
J134402+073332 & 0.0781 & 9.47 & 6.19 & 1631 & 0.22 & 13.3 & Y & Y & N & N \\
J134435+322149 & 0.2620 & 9.97 & 8.13 & 4036 & 7.78 & 13.4 & Y & Y & Y & Y \\
J134709+033837 & 0.0234 & 10.23 & 5.27 & 753 & 0.13 & 19.6 & N & Y & Y & Y \\
J134717+340855 & 0.0162 & 10.14 & 5.92 & 1304 & 0.25 & 14.9 & N & N & Y & Y \\
J134725+473315 & 0.4442 & 9.34 & 6.80 & 1384 & 8.34 & 4.6 & N & N & I & I \\
J134738+474301 & 0.0642 & 10.61 & 6.18 & 1013 & 3.24 & 17.9 & Y & Y & Y & Y \\
J134746+262611 & 0.0580 & 9.26 & 5.35 & 869 & 0.20 & 9.2 & N & N & Y & N \\
J135027+030433 & 0.1357 & 10.49 & 6.15 & 1403 & 0.24 & 18.4 & N & N & N & I \\
J135303+345047 & 0.1042 & 9.88 & 6.32 & 1183 & 5.94 & 4.6 & Y & Y & Y & Y \\
J135341+542239 & 0.1077 & 10.64 & 7.29 & 3617 & 4.51 & 16.9 & Y & Y & Y & I \\
J135405+090342 & 0.0649 & 10.56 & 7.51 & 4836 & 2.47 & 15.8 & Y & N & Y & I \\
J135417+420036 & 0.2317 & 10.49 & 7.62 & 3404 & 4.33 & 15.2 & Y & Y & Y & Y \\
J135444+024039 & 0.1390 & 9.37 & 6.90 & 1466 & 3.45 & 18.4 & Y & Y & Y & Y \\
J135531+071214 & 0.0800 & 9.66 & 5.68 & 974 & 0.21 & 13.9 & N & N & Y & I \\
J135559$-$011542 & 0.0246 & 10.32 & 5.09 & 875 & 0.34 & 17.8 & N & Y & Y & N \\
J135710+224337 & 0.2791 & 9.27 & 5.89 & 765 & 0.55 & 6.9 & Y & N & N & I \\
J135733+423336 & 0.3297 & 10.98 & 7.50 & 2561 & 2.42 & 13.5 & Y & Y & Y & Y \\
J135853+454756 & 0.2185 & 10.96 & 7.37 & 2380 & 5.61 & 6.6 & Y & Y & Y & Y \\
J140034+074236 & 0.1327 & 10.06 & 7.07 & 2247 & 4.52 & 13.4 & Y & Y & Y & Y \\
J140203+520831 & 0.1661 & 10.51 & 7.07 & 1967 & 5.14 & 16.8 & Y & Y & Y & Y \\
J140442+405649 & 0.2096 & 9.73 & 5.85 & 799 & 0.76 & 4.1 & N & N & I & Y \\
J140811+324350 & 0.3382 & 11.33 & 7.51 & 3349 & 0.97 & 11.2 & Y & N & Y & I \\
J140854+333536 & 0.3196 & 10.05 & 7.67 & 2671 & 2.48 & 12.8 & Y & Y & Y & Y \\
J141101+302046 & 0.0673 & 10.31 & 6.14 & 1507 & 0.52 & 15.1 & N & N & I & I \\
J141349+423334 & 0.0645 & 10.05 & 5.94 & 1508 & 1.36 & 16.8 & Y & N & Y & N \\
J141438$-$025945 & 0.0463 & 9.44 & 6.23 & 1695 & 1.06 & 18.3 & Y & Y & Y & N \\
J141447$-$000013 & 0.0476 & 10.78 & 5.36 & 727 & 0.36 & 20.1 & N & N & Y & Y \\
J141517+453622 & 0.0691 & 9.99 & 5.69 & 1144 & 0.15 & 17.0 & N & N & N & I \\
J141714+013409 & 0.0779 & 9.95 & 6.26 & 1829 & 0.92 & 19.4 & Y & Y & Y & I \\
J141726+413123 & 0.0862 & 10.49 & 6.25 & 1406 & 0.64 & 16.5 & N & N & Y & N \\
J142143+370134 & 0.1214 & 10.53 & 5.79 & 1182 & 0.29 & 16.0 & N & N & Y & N \\
J142211+393617 & 0.2109 & 9.47 & 6.01 & 844 & 0.28 & 14.3 & N & N & Y & N \\
J142456$-$002233 & 0.0790 & 9.36 & 5.93 & 765 & 0.35 & 19.7 & N & N & Y & N \\
J142540+260201 & 0.3349 & 10.27 & 8.46 & 4267 & 7.51 & 12.0 & Y & Y & Y & Y \\
J142549+345033 & 0.0761 & 10.50 & 5.86 & 1285 & 0.34 & 16.7 & Y & Y & N & I \\
J142554+174243 & 0.1076 & 10.51 & 6.83 & 2169 & 2.21 & 12.7 & Y & Y & Y & Y \\
J142611+471248 & 0.0733 & 10.06 & 7.05 & 2565 & 3.96 & 15.7 & Y & Y & Y & Y \\
J142625+153637 & 0.0555 & 10.75 & 6.88 & 1620 & 5.26 & 14.1 & Y & Y & Y & Y \\
J142844+203042 & 0.0892 & 9.75 & 6.55 & 1618 & 1.14 & 12.8 & Y & Y & Y & Y \\
J142918+343856 & 0.0997 & 10.43 & 6.02 & 1414 & 1.04 & 15.4 & Y & N & N & I \\
J143315$-$012119 & 0.0934 & 10.47 & 7.84 & 4237 & 1.79 & 17.3 & Y & Y & Y & Y \\
J143450+033842 & 0.0284 & 10.13 & 5.99 & 1418 & 3.29 & 19.4 & Y & N & Y & Y \\
J143552+341345 & 0.0449 & 9.68 & 5.46 & 749 & 4.25 & 16.1 & Y & Y & Y & Y \\
J143602+330753 & 0.0943 & 10.36 & 6.99 & 1716 & 1.83 & 14.7 & Y & Y & Y & Y \\
J143626+313306 & 0.2645 & 9.99 & 8.51 & 6810 & 5.73 & 13.4 & Y & Y & Y & Y \\
J143643$-$015613 & 0.1293 & 10.78 & 6.88 & 1711 & 3.08 & 17.6 & Y & Y & Y & Y \\
J143956+351129 & 0.1237 & 10.85 & 6.55 & 1696 & 0.25 & 16.0 & Y & N & N & N \\
J144005+331944 & 0.1797 & 10.85 & 8.41 & 7354 & 9.95 & 14.3 & Y & N & Y & Y \\
J144012+452726 & 0.0715 & 9.51 & 5.92 & 1099 & 0.34 & 17.0 & N & N & Y & N \\
J144028+372159 & 0.3357 & 10.75 & 8.85 & 7747 & 13.08 & 12.8 & Y & N & Y & Y \\
J144205$-$024803 & 0.3205 & 9.56 & 7.27 & 1944 & 2.25 & 14.4 & Y & N & Y & Y \\
J144328+273140 & 0.0971 & 10.40 & 6.26 & 1415 & 1.33 & 13.6 & Y & Y & I & Y \\
J144503+363744 & 0.0731 & 9.35 & 5.58 & 815 & 0.18 & 15.9 & N & N & Y & N \\
J144619+005318 & 0.1375 & 10.57 & 6.89 & 1675 & 2.18 & 19.1 & Y & Y & Y & Y \\
J144718+300709 & 0.2013 & 9.91 & 7.25 & 2057 & 8.79 & 13.6 & Y & Y & Y & Y \\
J144907+304657 & 0.1139 & 9.82 & 6.48 & 1676 & 1.02 & 14.6 & N & Y & Y & N \\
J144913+002406 & 0.4415 & 10.05 & 7.35 & 1765 & 5.35 & 15.1 & Y & -- & Y & -- \\
J145249+072436 & 0.1624 & 10.07 & 8.19 & 5177 & 0.68 & 12.2 & Y & Y & Y & Y \\
J145259+352600 & 0.1236 & 10.33 & 6.93 & 1829 & 3.07 & 16.0 & Y & Y & Y & Y \\
J145635+000733 & 0.1865 & 10.86 & 7.67 & 4207 & 2.93 & 17.6 & Y & Y & Y & Y \\
J145807+003950 & 0.2790 & 10.69 & 8.18 & 6402 & 6.12 & 16.3 & Y & Y & Y & Y \\
J145810+515457 & 0.1683 & 10.32 & 6.93 & 2021 & 3.50 & 15.7 & Y & Y & Y & Y \\
J145850$-$011914 & 0.0379 & 10.28 & 5.55 & 1196 & 0.06 & 19.2 & N & N & Y & Y \\
J145908+311111 & 0.0894 & 10.99 & 6.59 & 2299 & 3.62 & 14.5 & Y & N & Y & Y \\
J145915+355223 & 0.2096 & 10.46 & 7.24 & 2095 & 2.25 & 14.9 & Y & Y & Y & Y \\
J150434+354551 & 0.2834 & 11.21 & 7.35 & 2371 & 1.10 & 7.7 & Y & Y & Y & Y \\
J150502+130201 & 0.2045 & 9.15 & 6.44 & 995 & 4.96 & 11.7 & Y & Y & Y & Y \\
J150505+364916 & 0.2173 & 9.23 & 6.81 & 1725 & 2.88 & 3.3 & Y & Y & Y & N \\
J150526+052836 & 0.0851 & 10.28 & 5.94 & 1257 & 0.26 & 13.8 & Y & Y & N & N \\
J150543+221832 & 0.2011 & 9.30 & 6.96 & 1424 & 5.04 & 12.4 & Y & Y & Y & Y \\
J150611+480315 & 0.0859 & 9.99 & 5.70 & 1089 & 0.13 & 16.7 & N & N & N & I \\
J150620+293957 & 0.0593 & 10.47 & 7.33 & 4084 & 7.55 & 14.3 & Y & Y & Y & Y \\
J150714+560343 & 0.3225 & 11.04 & 8.38 & 6666 & 4.15 & 6.1 & Y & N & Y & Y \\
J150720+022327 & 0.0430 & 9.94 & 6.10 & 1571 & 0.18 & 19.3 & N & N & Y & Y \\
J150735+410814 & 0.0584 & 9.67 & 5.72 & 923 & 0.17 & 17.1 & N & N & Y & N \\
J150843+405554 & 0.0302 & 9.95 & 5.92 & 1383 & 0.57 & 18.6 & N & N & Y & Y \\
J151016+042448 & 0.1381 & 10.73 & 7.51 & 3164 & 5.14 & 18.4 & Y & Y & Y & Y \\
J151020+554721 & 0.1499 & 10.48 & 7.07 & 1865 & 8.82 & 16.7 & Y & Y & Y & Y \\
J151022+030220 & 0.0953 & 10.45 & 6.81 & 1857 & 1.75 & 19.1 & Y & Y & Y & Y \\
J151046+011819 & 0.3745 & 11.12 & 7.87 & 3002 & 4.42 & 15.2 & Y & Y & Y & Y \\
J151102+112146 & 0.1133 & 9.46 & 6.66 & 999 & 3.73 & 13.6 & Y & Y & Y & Y \\
J151215+020316 & 0.2199 & 11.36 & 7.64 & 3281 & 9.55 & 17.0 & Y & N & Y & I \\
J151240+473127 & 0.0791 & 10.35 & 6.11 & 1309 & 0.61 & 16.7 & N & N & N & N \\
J151323+340734 & 0.1098 & 10.17 & 6.70 & 2118 & 2.10 & 16.1 & Y & Y & Y & Y \\
J151809+044309 & 0.0385 & 10.52 & 5.96 & 1508 & 1.07 & 13.6 & Y & Y & N & Y \\
J151852+384737 & 0.1573 & 10.56 & 7.39 & 3072 & 2.07 & 15.5 & Y & Y & Y & Y \\
J151910+042342 & 0.0780 & 10.59 & 5.91 & 1103 & 2.17 & 19.4 & Y & Y & N & N \\
J151930+051540 & 0.0378 & 10.58 & 5.97 & 1501 & 0.61 & 13.4 & Y & N & Y & N \\
J152005+453249 & 0.1366 & 10.76 & 6.41 & 1733 & 4.54 & 16.1 & N & N & I & I \\
J152050+080121 & 0.0756 & 9.99 & 6.33 & 1719 & 0.52 & 14.9 & Y & Y & Y & N \\
J152053+082348 & 0.0311 & 10.64 & 5.41 & 713 & 0.20 & 14.7 & N & N & Y & Y \\
J152349+373201 & 0.1951 & 11.29 & 7.10 & 2077 & 1.92 & 14.3 & Y & Y & Y & Y \\
J152531+321440 & 0.2342 & 10.73 & 6.77 & 1420 & 0.28 & 14.7 & N & N & Y & Y \\
J152645+090425 & 0.3825 & 10.02 & 8.11 & 3914 & 2.04 & 10.8 & Y & Y & Y & Y \\
J152646+350659 & 0.1508 & 10.83 & 7.55 & 3074 & 15.39 & 15.6 & Y & Y & Y & Y \\
J152706+335813 & 0.0545 & 9.48 & 5.44 & 817 & 1.19 & 17.9 & Y & Y & Y & Y \\
J152722+015119 & 0.3826 & 10.32 & 8.49 & 5091 & 7.07 & 9.5 & Y & Y & Y & Y \\
J152811+355900 & 0.1924 & 10.43 & 6.80 & 1735 & 2.74 & 15.0 & Y & N & I & Y \\
J153118+351948 & 0.1152 & 10.31 & 6.30 & 1395 & 0.23 & 16.0 & Y & N & Y & I \\
J153501+033829 & 0.4207 & 10.74 & 8.15 & 4176 & 3.42 & 14.7 & Y & -- & Y & -- \\
J153908+322425 & 0.0315 & 10.15 & 5.35 & 990 & 1.53 & 17.4 & N & Y & Y & Y \\
J154110+063629 & 0.1274 & 10.40 & 7.23 & 2661 & 8.50 & 15.8 & Y & Y & Y & Y \\
J154535+000927 & 0.0904 & 9.95 & 5.41 & 730 & 0.19 & 19.3 & N & N & N & N \\
J154746+115014 & 0.0354 & 10.92 & 6.40 & 2117 & 2.70 & 14.5 & Y & Y & Y & Y \\
J154853+213332 & 0.0764 & 9.78 & 5.68 & 1011 & 0.12 & 14.8 & Y & Y & N & N \\
J154950+305110 & 0.1553 & 10.03 & 7.48 & 2972 & 7.06 & 14.7 & Y & Y & Y & Y \\
J155059+031559 & 0.3935 & 11.02 & 8.73 & 7886 & 13.98 & 14.9 & Y & N & Y & I \\
J155229+200721 & 0.0886 & 9.76 & 7.40 & 2624 & 4.27 & 13.8 & Y & Y & Y & Y \\
J155309+134404 & 0.0346 & 9.95 & 5.80 & 1437 & 0.17 & 13.7 & Y & N & Y & N \\
J155409+190622 & 0.0364 & 10.75 & 5.86 & 1382 & 0.70 & 14.6 & Y & N & N & I \\
J155435+433055 & 0.2378 & 9.76 & 7.27 & 2719 & 4.47 & 3.3 & Y & Y & Y & Y \\
J155447+062619 & 0.0517 & 9.60 & 5.02 & 726 & 0.11 & 16.2 & N & N & I & I \\
J155549+071026 & 0.1982 & 11.73 & 8.03 & 5706 & 5.57 & 13.4 & Y & Y & Y & Y \\
J155807+120412 & 0.0156 & 10.12 & 5.93 & 1676 & 1.64 & 13.8 & Y & Y & Y & Y \\
J155934+385321 & 0.2823 & 9.16 & 6.50 & 1027 & 7.86 & 3.1 & Y & Y & Y & Y \\
J160227+425922 & 0.1861 & 10.58 & 8.23 & 5347 & 9.78 & 15.2 & Y & Y & Y & Y \\
J160300+053538 & 0.0643 & 10.35 & 6.39 & 1375 & 1.02 & 15.9 & Y & Y & Y & Y \\
J160354+115614 & 0.0486 & 9.89 & 5.39 & 970 & 0.08 & 13.3 & N & N & Y & I \\
J160455+280956 & 0.0772 & 11.20 & 7.74 & 3709 & 4.79 & 15.7 & Y & Y & Y & Y \\
J160720+333428 & 0.1227 & 10.64 & 6.74 & 1949 & 1.36 & 16.0 & Y & Y & Y & N \\
J160725+194702 & 0.1663 & 11.19 & 7.55 & 3520 & 5.84 & 11.3 & Y & Y & Y & Y \\
J160726+234027 & 0.0871 & 10.58 & 6.62 & 1987 & 3.86 & 14.7 & Y & Y & Y & Y \\
J160746+345049 & 0.0542 & 9.35 & 6.85 & 1631 & 9.92 & 16.1 & Y & Y & Y & Y \\
J161104+534956 & 0.4355 & 11.12 & 7.78 & 2572 & 3.83 & 5.4 & Y & Y & Y & Y \\
J161141+495847 & 0.1167 & 9.63 & 7.76 & 3495 & 3.97 & 17.9 & Y & Y & Y & Y \\
J161244+244405 & 0.1123 & 9.88 & 5.95 & 1194 & 0.07 & 15.2 & N & N & N & I \\
J161722+150807 & 0.0566 & 10.44 & 7.29 & 5176 & 1.94 & 14.9 & Y & N & Y & I \\
J161740+350015 & 0.0299 & 11.13 & 5.63 & 1233 & 0.71 & 19.2 & Y & Y & N & I \\
J161907+055512 & 0.1183 & 10.58 & 5.95 & 1025 & 3.91 & 13.4 & Y & Y & Y & Y \\
J161921+273121 & 0.1476 & 10.16 & 6.45 & 1740 & 0.47 & 14.8 & Y & N & N & I \\
J161941+274940 & 0.1186 & 9.90 & 5.59 & 741 & 0.09 & 16.6 & N & N & Y & N \\
J162358+214913 & 0.0320 & 10.06 & 5.56 & 1272 & 0.11 & 17.0 & N & N & N & N \\
J162437+370155 & 0.1947 & 10.53 & 7.91 & 4289 & 6.84 & 16.0 & Y & Y & Y & Y \\
J162515+381240 & 0.3477 & 10.44 & 6.14 & 1138 & 0.24 & 7.4 & Y & Y & N & N \\
J162636+350242 & 0.0342 & 10.09 & 5.86 & 1120 & 4.66 & 18.1 & Y & Y & N & Y \\
J163015+134708 & 0.4304 & 10.36 & 8.40 & 4280 & 4.26 & 11.1 & Y & -- & Y & -- \\
J163039+094256 & 0.1141 & 10.53 & 6.43 & 1639 & 1.52 & 11.8 & Y & Y & N & N \\
J163228$-$002843 & 0.0704 & 10.20 & 6.25 & 1375 & 1.31 & 19.7 & N & N & Y & Y \\
J163255+160632 & 0.0763 & 9.28 & 5.88 & 1240 & 0.44 & 14.8 & Y & Y & N & N \\
J163641+195954 & 0.1503 & 10.44 & 7.40 & 2840 & 7.42 & 14.7 & Y & Y & I & Y \\
J163709+113404 & 0.0918 & 10.38 & 7.35 & 4689 & 4.48 & 12.9 & Y & Y & Y & Y \\
J163745+163543 & 0.0715 & 9.08 & 5.80 & 801 & 0.27 & 14.9 & N & N & N & N \\
J163809+284521 & 0.0543 & 10.28 & 5.54 & 1216 & 0.25 & 15.4 & Y & N & N & I \\
J163931+292744 & 0.1740 & 10.84 & 5.62 & 774 & 0.18 & 14.5 & Y & Y & Y & I \\
J164412+264634 & 0.0472 & 9.57 & 6.46 & 2681 & 0.98 & 12.7 & Y & Y & Y & I \\
J164741+354228 & 0.3389 & 9.44 & 6.95 & 1979 & 2.91 & 2.2 & Y & Y & Y & Y \\
J164937+404217 & 0.3376 & 9.14 & 7.17 & 1912 & 11.55 & 2.8 & Y & Y & Y & Y \\
J164953+241101 & 0.2786 & 10.44 & 7.88 & 3802 & 13.81 & 14.0 & Y & Y & Y & Y \\
J165353+241107 & 0.1998 & 9.32 & 6.23 & 1358 & 0.08 & 8.4 & N & N & Y & Y \\
J165447+355816 & 0.1419 & 10.50 & 6.54 & 1573 & 4.38 & 16.7 & Y & Y & Y & Y \\
J165620+341553 & 0.2203 & 9.32 & 5.92 & 713 & 2.82 & 2.1 & Y & Y & Y & Y \\
J165644+390925 & 0.0717 & 10.07 & 5.52 & 989 & 1.39 & 18.7 & Y & Y & I & Y \\
J170050+275149 & 0.0560 & 10.12 & 5.87 & 1320 & 0.16 & 13.4 & N & N & N & Y \\
J170259+334541 & 0.0985 & 10.53 & 5.97 & 1102 & 1.06 & 18.2 & Y & N & Y & I \\
J170306+631005 & 0.0809 & 10.20 & 5.84 & 1067 & 0.19 & 19.8 & Y & Y & Y & N \\
J170449+301823 & 0.2332 & 9.81 & 6.69 & 1538 & 2.87 & 2.6 & Y & Y & Y & Y \\
J171104+373041 & 0.3059 & 9.22 & 6.25 & 1074 & 0.81 & 2.3 & N & Y & N & N \\
J171352+225814 & 0.1359 & 10.31 & 6.85 & 1603 & 2.25 & 15.0 & Y & Y & Y & I \\
J171533+333139 & 0.2426 & 10.39 & 7.08 & 1760 & 3.42 & 2.9 & Y & Y & Y & Y \\
J172053+274345 & 0.2846 & 10.90 & 8.14 & 4448 & 12.85 & 14.8 & Y & Y & Y & Y \\
J172433+274334 & 0.3055 & 9.47 & 6.46 & 1389 & 0.47 & 14.6 & Y & N & Y & I \\
J172626+371113 & 0.1254 & 10.47 & 6.82 & 1989 & 6.07 & 3.2 & Y & Y & Y & Y \\
J210257+000631 & 0.1235 & 10.86 & 6.77 & 1705 & 3.55 & 17.2 & Y & Y & Y & I \\
J210325+003510 & 0.3656 & 10.61 & 7.64 & 3282 & 11.09 & 12.6 & Y & Y & Y & Y \\
J210917+001619 & 0.0500 & 10.61 & 6.72 & 2852 & 2.24 & 18.4 & Y & N & Y & Y \\
J211438+111321 & 0.0843 & 10.24 & 6.45 & 1579 & 4.74 & 18.2 & Y & Y & Y & Y \\
J212133+023746 & 0.3626 & 10.00 & 7.22 & 2425 & 4.37 & 3.4 & Y & Y & Y & Y \\
J212248+005948 & 0.3335 & 9.93 & 7.11 & 1794 & 3.52 & 4.2 & Y & Y & Y & I \\
J213439$-$071642 & 0.0637 & 10.29 & 5.37 & 825 & 0.10 & 18.9 & Y & Y & Y & Y \\
J214156+003649 & 0.0905 & 10.92 & 6.42 & 1842 & 1.97 & 17.4 & Y & N & N & N \\
J214221$-$082153 & 0.0721 & 10.75 & 7.00 & 2886 & 2.40 & 17.1 & Y & Y & Y & I \\
J215226$-$081024 & 0.0345 & 9.92 & 5.84 & 1128 & 0.21 & 19.5 & N & N & Y & Y \\
J221944+004514 & 0.0872 & 9.48 & 5.46 & 861 & 0.27 & 18.5 & N & N & N & N \\
J222136+005052 & 0.0609 & 10.53 & 6.55 & 2127 & 6.26 & 19.0 & Y & Y & Y & Y \\
J223528+000014 & 0.1916 & 10.63 & 6.83 & 2207 & 0.79 & 9.2 & Y & Y & Y & Y \\
J224828+124049 & 0.1468 & 10.81 & 6.79 & 2030 & 2.03 & 17.4 & Y & Y & Y & Y \\
J233935+264713 & 0.3458 & 9.10 & 6.17 & 806 & 8.44 & 4.0 & N & N & Y & I \\
J234422+075929 & 0.0697 & 10.62 & 6.30 & 1734 & 1.22 & 8.5 & N & N & Y & I \\
J235236$-$025844 & 0.2415 & 9.84 & 6.60 & 1327 & 5.54 & 5.7 & Y & Y & Y & Y \\
\end{longtable}

\setlength{\tabcolsep}{8pt}
\begin{longtable}{lccccccl}
\caption{Results for the 185 galaxies of the four comparison groups. The results are given as in Table~\ref{tab:all}. A dash marks a galaxy without a usable older spectrum. The last column gives the dwarf galaxy of the sample to which a massive AGN was matched.}
\label{tab:groups}\\
\toprule
Name & $z$ & $\Delta t$ & \multicolumn{2}{c}{Main test} & \multicolumn{2}{c}{Forbidden-line test} & Matched dwarf \\
(J2000) & & (yr) & DESI & SDSS & DESI & SDSS & \\
\midrule
\endfirsthead
\multicolumn{8}{l}{\textbf{Table~\thetable}, continued.}\\
\toprule
Name & $z$ & $\Delta t$ & \multicolumn{2}{c}{Main test} & \multicolumn{2}{c}{Forbidden-line test} & Matched dwarf \\
(J2000) & & (yr) & DESI & SDSS & DESI & SDSS & \\
\midrule
\endhead
\bottomrule
\endfoot
\multicolumn{8}{l}{\textit{Starbursts} (30)} \\*
J005917+000957 & 0.3488 & 4.3 & Y & Y & I & Y &  \\
J005927$-$005629 & 0.2606 & 4.6 & N & N & N & N &  \\
J011628+002721 & 0.1948 & 5.1 & N & N & Y & N &  \\
J012230$-$003429 & 0.1740 & 5.0 & N & N & N & N &  \\
J012530+083402 & 0.3394 & 2.2 & N & N & Y & N &  \\
J012613+004458 & 0.2078 & 4.9 & N & N & N & I &  \\
J012623+000256 & 0.2721 & 4.5 & N & N & N & Y &  \\
J013303+005102 & 0.3128 & 4.4 & N & N & N & Y &  \\
J013605+151915 & 0.3734 & 2.0 & N & N & Y & I &  \\
J014158+003923 & 0.2488 & 4.7 & N & N & N & N &  \\
J014301+121237 & 0.3334 & 2.3 & N & N & N & I &  \\
J014441$-$000137 & 0.2604 & 4.6 & N & N & N & N &  \\
J014445$-$010703 & 0.2915 & 4.4 & N & N & N & N &  \\
J014701+002741 & 0.2356 & 4.6 & N & N & N & I &  \\
J073608+310946 & 0.3115 & 3.2 & N & N & I & I &  \\
J075044+161417 & 0.3299 & 2.4 & N & N & Y & I &  \\
J094314+431836 & 0.3489 & 5.2 & N & N & I & Y &  \\
J123408+352435 & 0.2159 & -- & N & -- & N & -- &  \\
J125223+530841 & 0.2006 & 3.5 & N & N & N & I &  \\
J130650+334022 & 0.2335 & 2.6 & N & N & N & N &  \\
J131602+565305 & 0.3517 & 2.9 & N & N & N & I &  \\
J133610+332730 & 0.2560 & 2.6 & N & N & I & I &  \\
J134403+513827 & 0.3626 & 4.5 & N & N & N & N &  \\
J142553+404509 & 0.2804 & 2.6 & N & N & Y & N &  \\
J144836+424417 & 0.3592 & 3.2 & N & N & N & N &  \\
J150402+442422 & 0.3611 & -- & Y & -- & Y & -- &  \\
J152302+422002 & 0.3529 & 3.1 & N & N & Y & N &  \\
J160745+321751 & 0.3013 & 2.3 & N & N & Y & Y &  \\
J161447+303143 & 0.3210 & 3.0 & N & N & N & I &  \\
J233158+085518 & 0.2018 & 2.5 & N & N & I & I &  \\
\addlinespace[4pt]
\multicolumn{8}{l}{\textit{Matched massive AGN} (54)} \\*
J001852+010758 & 0.0639 & 19.8 & Y & Y & Y & Y & J134746+262611 \\
J020312$-$090433 & 0.1702 & 17.2 & Y & Y & Y & N & J091738+333939 \\
J021121+005026 & 0.1982 & 15.6 & Y & N & I & I & J142211+393617 \\
J030036+001013 & 0.1918 & 17.9 & N & N & N & N & J150543+221832 \\
J031158+004847 & 0.4389 & 13.9 & Y & -- & Y & -- & J134725+473315 \\
J082236+541836 & 0.0863 & 15.4 & Y & Y & Y & Y & J120422$-$012203 \\
J084717+211208 & 0.3126 & 6.2 & Y & N & I & N & J172433+274334 \\
J085122+311310 & 0.1925 & 15.3 & Y & Y & Y & Y & J002459$-$090027 \\
J085649+355459 & 0.0761 & 17.5 & Y & Y & Y & Y & J123235+060309 \\
J094145+414641 & 0.2110 & 15.7 & Y & Y & Y & Y & J123840$-$000744 \\
J094554+423839 & 0.0750 & 17.5 & Y & N & Y & Y & J132757+362624 \\
J100256+433338 & 0.0745 & 17.5 & Y & Y & Y & Y & J112703+435236 \\
J102320+231629 & 0.3433 & 6.8 & Y & Y & Y & Y & J164741+354228 \\
J102326+080511 & 0.1041 & 16.9 & N & N & Y & N & J221944+004514 \\
J110540+035309 & 0.0999 & 18.3 & Y & Y & Y & Y & J151102+112146 \\
J113854+550327 & 0.0574 & 17.1 & Y & Y & I & I & J141438$-$025945 \\
J114124+552608 & 0.0506 & 17.1 & N & Y & Y & N & J122711+630646 \\
J114250+594806 & 0.0441 & 13.6 & N & N & Y & N & J082601+080809 \\
J115049+340505 & 0.0647 & 15.7 & Y & Y & Y & N & J131659+035319 \\
J115134$-$032752 & 0.3743 & 14.6 & Y & N & Y & I & J233935+264713 \\
J120010$-$020451 & 0.0913 & 18.3 & Y & Y & Y & Y & J105150+332555 \\
J124157+535343 & 0.2806 & 15.0 & Y & Y & Y & I & J135710+224337 \\
J125027+001345 & 0.0468 & 21.0 & Y & Y & Y & Y & J160746+345049 \\
J125042$-$024931 & 0.0472 & 20.0 & Y & Y & Y & Y & J104326+110524 \\
J125405+081315 & 0.0524 & 14.2 & Y & N & Y & N & J152706+335813 \\
J125501+495653 & 0.2774 & 14.8 & Y & Y & Y & Y & J075621+324846 \\
J125529+285946 & 0.2580 & 9.6 & Y & Y & Y & Y & J092207+573129 \\
J125913+355119 & 0.0278 & 15.4 & Y & Y & Y & N & J090337+463951 \\
J131543+554704 & 0.0810 & 17.4 & Y & Y & Y & Y & J130509$-$033209 \\
J132056+013013 & 0.0202 & 19.8 & Y & N & N & N & J120303+565500 \\
J133439+095527 & 0.0689 & 14.0 & N & Y & N & N & J142456$-$002233 \\
J135214+331207 & 0.0601 & 15.9 & Y & Y & Y & I & J110728+010513 \\
J135357+332745 & 0.0766 & 14.1 & Y & Y & Y & Y & J163745+163543 \\
J140314+494006 & 0.1605 & 11.4 & Y & Y & Y & Y & J104403+282628 \\
J140553+430900 & 0.3814 & 3.7 & Y & Y & Y & Y & J074831+254437 \\
J141155+005021 & 0.2009 & 17.6 & Y & -- & I & -- & J150502+130201 \\
J141435+003312 & 0.1811 & 17.9 & Y & Y & Y & I & J111847$-$015930 \\
J142740+030540 & 0.2219 & 16.4 & Y & Y & Y & I & J124040+612454 \\
J143222+062059 & 0.0876 & 14.7 & Y & Y & Y & Y & J134244+325023 \\
J143842+450640 & 0.1027 & 17.3 & Y & Y & N & N & J130724+085144 \\
J145231+300924 & 0.0722 & 14.9 & Y & Y & N & N & J163255+160632 \\
J150210+411311 & 0.3991 & 6.9 & Y & Y & Y & Y & J013058$-$053955 \\
J152345+322822 & 0.0787 & 16.6 & N & Y & Y & Y & J074831+464455 \\
J152751+115049 & 0.2181 & 12.4 & Y & Y & Y & Y & J020427$-$043739 \\
J152815+384225 & 0.2007 & 15.8 & Y & Y & Y & I & J094944+443954 \\
J153723+494141 & 0.1190 & 16.3 & Y & Y & Y & I & J084451+232919 \\
J154610+125856 & 0.0553 & 12.5 & Y & Y & N & N & J115734+562509 \\
J155145+065837 & 0.0702 & 14.9 & Y & Y & Y & Y & J103928+562058 \\
J160312+101111 & 0.2264 & 11.4 & Y & Y & Y & N & J165620+341553 \\
J162331+441233 & 0.2209 & 15.6 & Y & Y & Y & Y & J075903+384226 \\
J164902+214153 & 0.0574 & 16.8 & N & N & Y & N & J144503+363744 \\
J212429+010621 & 0.1346 & 9.7 & Y & Y & Y & Y & J135444+024039 \\
J221914+185438 & 0.3406 & 5.2 & Y & Y & Y & I & J164937+404217 \\
J225550+125054 & 0.0799 & 18.5 & Y & Y & Y & Y & J134402+073332 \\
\addlinespace[4pt]
\multicolumn{8}{l}{\textit{No published broad line} (59)} \\*
J004020+000008 & 0.2319 & 16.2 & N & N & Y & N &  \\
J005343$-$030107 & 0.0692 & 9.4 & N & N & N & I &  \\
J005403+090340 & 0.0801 & 2.8 & N & N & N & I &  \\
J011647+214041 & 0.1961 & 5.1 & Y & Y & Y & I &  \\
J013113+215335 & 0.2019 & 6.6 & N & N & N & I &  \\
J014552+120912 & 0.3851 & 2.2 & Y & Y & Y & Y &  \\
J020840+280335 & 0.2723 & 6.9 & N & N & Y & I &  \\
J025437$-$075157 & 0.1474 & 18.2 & N & N & N & I &  \\
J032005$-$005839 & 0.0626 & 18.9 & N & N & N & I &  \\
J072858+365457 & 0.0599 & 19.8 & Y & N & N & N &  \\
J074101+252830 & 0.2863 & 8.6 & N & N & Y & N &  \\
J074817+311258 & 0.2457 & 11.0 & Y & Y & Y & Y &  \\
J075911+284833 & 0.0588 & 19.0 & N & N & N & N &  \\
J082907+275654 & 0.0420 & 17.4 & N & N & N & N &  \\
J084114+034332 & 0.0698 & 17.8 & N & N & N & N &  \\
J084847+461910 & 0.1680 & 17.1 & Y & Y & Y & Y &  \\
J092728+392215 & 0.1590 & 8.7 & N & N & Y & N &  \\
J093147+063503 & 0.0855 & 17.5 & N & N & Y & N &  \\
J103121+001352 & 0.0285 & 20.3 & N & N & N & I &  \\
J104448+374838 & 0.3274 & 4.4 & Y & N & I & I &  \\
J112503$-$064555 & 0.2248 & 11.3 & N & N & N & N &  \\
J113102$-$010122 & 0.2424 & 17.5 & Y & Y & Y & Y &  \\
J120256+012906 & 0.0842 & 19.4 & N & N & N & N &  \\
J120443$-$033304 & 0.0470 & 19.0 & N & N & N & N &  \\
J125324+263105 & 0.0597 & 14.0 & N & N & Y & I &  \\
J125731+015559 & 0.2522 & 16.8 & N & N & N & N &  \\
J132025+075056 & 0.0400 & 15.9 & Y & Y & N & N &  \\
J132651+263528 & 0.0235 & 15.5 & N & N & N & N &  \\
J132917+223340 & 0.0315 & 14.4 & N & N & Y & Y &  \\
J133702+052911 & 0.0354 & 19.4 & N & N & N & I &  \\
J134939+420241 & 0.0411 & 18.1 & N & N & N & I &  \\
J135318+134556 & 0.0506 & 14.3 & Y & Y & N & N &  \\
J141944+404820 & 0.1197 & 15.4 & N & N & N & N &  \\
J142543+334527 & 0.0717 & 15.0 & N & Y & N & N &  \\
J144010+003705 & 0.0824 & 19.4 & N & Y & N & N &  \\
J145625+293918 & 0.0581 & 14.5 & N & N & Y & I &  \\
J150428+361547 & 0.3741 & 3.0 & Y & Y & Y & Y &  \\
J151055+055014 & 0.0941 & 13.7 & N & N & N & N &  \\
J151215+205335 & 0.0744 & 13.1 & N & N & Y & N &  \\
J152254+113454 & 0.1236 & 12.5 & N & N & N & N &  \\
J152754+390257 & 0.0606 & 17.0 & N & N & N & I &  \\
J154041+182522 & 0.0894 & 14.6 & N & N & N & Y &  \\
J154059+315507 & 0.0528 & 17.1 & N & N & Y & N &  \\
J155109+333301 & 0.1280 & 15.7 & Y & Y & Y & Y &  \\
J155509+260325 & 0.3030 & 10.1 & N & N & N & N &  \\
J160105+490604 & 0.4013 & 2.9 & Y & Y & Y & N &  \\
J160331+111125 & 0.0687 & 13.0 & N & N & Y & N &  \\
J161545+322359 & 0.0212 & 16.7 & N & N & Y & Y &  \\
J161752+125937 & 0.0338 & 15.3 & N & N & Y & Y &  \\
J161944+315128 & 0.2836 & 2.3 & Y & N & N & N &  \\
J163827+344657 & 0.3447 & 2.2 & Y & Y & Y & Y &  \\
J170803+273156 & 0.0640 & 12.3 & N & N & Y & Y &  \\
J203802+003648 & 0.0832 & 17.4 & Y & Y & N & N &  \\
J211432+010533 & 0.0979 & 17.9 & Y & N & Y & Y &  \\
J213204+005110 & 0.1805 & 15.2 & N & Y & N & N &  \\
J215200$-$073951 & 0.0634 & 18.9 & N & N & Y & N &  \\
J220819+262718 & 0.2037 & 7.5 & N & N & N & N &  \\
J233512$-$100040 & 0.2429 & 15.3 & Y & Y & Y & Y &  \\
J233958$-$083558 & 0.1932 & 16.0 & Y & N & Y & Y &  \\
\addlinespace[4pt]
\multicolumn{8}{l}{\textit{Star-forming ratios} (42)} \\*
J004236+160202 & 0.2474 & 13.8 & N & N & Y & N &  \\
J004529+133908 & 0.2951 & 16.2 & Y & Y & Y & Y &  \\
J005258+035707 & 0.3824 & 3.6 & N & N & N & N &  \\
J012905$-$095229 & 0.0872 & 12.8 & N & N & Y & Y &  \\
J013915+095949 & 0.4495 & 2.0 & Y & N & Y & I &  \\
J020038$-$005955 & 0.2530 & 9.4 & N & N & Y & N &  \\
J073759+472313 & 0.4389 & 2.1 & N & N & N & I &  \\
J074719+215828 & 0.3526 & 2.3 & N & N & N & N &  \\
J075838+252558 & 0.1611 & 16.3 & N & N & Y & N &  \\
J085859+502806 & 0.3045 & 5.3 & N & N & Y & N &  \\
J092336+544839 & 0.2225 & 16.4 & N & N & Y & N &  \\
J095603+374552 & 0.1825 & 15.1 & N & N & Y & N &  \\
J095721+365244 & 0.0537 & 17.0 & N & N & Y & Y &  \\
J100134+323422 & 0.3471 & 2.2 & N & N & Y & N &  \\
J100641+483719 & 0.4051 & 5.8 & N & N & N & N &  \\
J101922+490710 & 0.0547 & 7.8 & N & N & Y & I &  \\
J102131+082419 & 0.0327 & 18.3 & Y & N & Y & N &  \\
J103924+022639 & 0.0190 & 19.6 & Y & N & Y & I &  \\
J110544+324542 & 0.0791 & -- & N & -- & N & -- &  \\
J112536+542257 & 0.0206 & 18.6 & Y & Y & Y & Y &  \\
J112637+380302 & 0.2468 & 13.5 & N & N & N & I &  \\
J115928+424142 & 0.3545 & 4.3 & N & Y & N & I &  \\
J122219$-$020305 & 0.0206 & 19.6 & N & Y & Y & Y &  \\
J122404+011123 & 0.0239 & 20.6 & N & N & Y & I &  \\
J122722+523126 & 0.2470 & 7.1 & N & N & Y & Y &  \\
J124050+043133 & 0.0025 & 19.8 & Y & N & Y & Y &  \\
J125156+271057 & 0.2325 & 12.0 & N & N & Y & N &  \\
J125734+365449 & 0.2234 & 4.9 & Y & Y & Y & Y &  \\
J133248+371240 & 0.2838 & 3.9 & Y & Y & Y & I &  \\
J133903+354411 & 0.3821 & 8.7 & N & N & N & N &  \\
J142134+375434 & 0.0597 & 16.8 & Y & N & Y & I &  \\
J142221$-$001038 & 0.0739 & -- & Y & -- & Y & -- &  \\
J144021+044433 & 0.3976 & 8.0 & Y & Y & Y & I &  \\
J145428+004434 & 0.1322 & 18.4 & N & N & I & Y &  \\
J145737+114034 & 0.2545 & 7.3 & Y & Y & Y & Y &  \\
J154049+390350 & 0.2395 & 13.7 & N & N & I & I &  \\
J154814+072710 & 0.4170 & 11.3 & N & -- & Y & -- &  \\
J170759+391028 & 0.1274 & 8.6 & Y & N & Y & Y &  \\
J205021+010829 & 0.0281 & 18.8 & Y & N & Y & I &  \\
J215637$-$070007 & 0.0659 & 18.8 & N & N & Y & Y &  \\
J220027$-$015834 & 0.3788 & 2.9 & Y & Y & Y & I &  \\
J233655+040111 & 0.2783 & 2.3 & Y & Y & Y & Y &  \\
\end{longtable}
}


\begin{thebibliography}{}

\bibitem[{Abdurro'uf} et~al.(2022){Abdurro'uf}, Accetta, Aerts, et~al.]{sdss17}
{Abdurro'uf}, K.~Accetta, C.~Aerts, et~al. {The Seventeenth Data Release of the Sloan Digital
Sky Surveys: complete release of MaNGA, MaStar, and APOGEE-2 data}. \emph{The Astrophysical
Journal Supplement Series}, 259:\penalty0 35, 2022. \doi{10.3847/1538-4365/ac4414}.

\bibitem[{Astropy Collaboration} et~al.(2022){Astropy Collaboration}, Price-Whelan, Lim,
et~al.]{astropy}
{Astropy Collaboration}, A.~M. Price-Whelan, P.~L. Lim, et~al. {The Astropy Project: sustaining
and growing a community-oriented open-source project and the latest major release (v5.0) of the
core package}. \emph{The Astrophysical Journal}, 935:\penalty0 167, 2022.
\doi{10.3847/1538-4357/ac7c74}.

\bibitem[Baldassare et~al.(2016)Baldassare, Reines, Gallo, et~al.]{baldassare16}
V.~F. Baldassare, A.~E. Reines, E.~Gallo, et~al. {Multi-epoch spectroscopy of dwarf galaxies
with AGN signatures: identifying sources with persistent broad H$\alpha$ emission}. \emph{The
Astrophysical Journal}, 829:\penalty0 57, 2016. \doi{10.3847/0004-637X/829/1/57}.

\bibitem[Burke et~al.(2021)Burke, Liu, Chen, Shen, and Guo]{burke21}
C.~J. Burke, X.~Liu, Y.-C. Chen, Y.~Shen, and H.~Guo. {On the AGN nature of broad Balmer
emission in four low-redshift metal-poor galaxies}. \emph{Monthly Notices of the Royal
Astronomical Society}, 504:\penalty0 543--550, 2021. \doi{10.1093/mnras/stab912}.

\bibitem[Cappellari(2023)]{ppxf}
M.~Cappellari. {Full spectrum fitting with photometry in \textsc{ppxf}: stellar population
versus dynamical masses, non-parametric star formation history and metallicity for 3200 LEGA-C
galaxies at redshift $z\approx0.8$}. \emph{Monthly Notices of the Royal Astronomical Society},
526:\penalty0 3273--3300, 2023. \doi{10.1093/mnras/stad2597}.

\bibitem[Dawson et~al.(2013)Dawson, Schlegel, Ahn, et~al.]{boss}
K.~S. Dawson, D.~J. Schlegel, C.~P. Ahn, et~al. {The Baryon Oscillation Spectroscopic Survey of
SDSS-III}. \emph{The Astronomical Journal}, 145:\penalty0 10, 2013.
\doi{10.1088/0004-6256/145/1/10}.

\bibitem[{DESI Collaboration} et~al.(2022){DESI Collaboration}, Abareshi, Aguilar,
et~al.]{desiinst}
{DESI Collaboration}, B.~Abareshi, J.~Aguilar, et~al. {Overview of the instrumentation for the
Dark Energy Spectroscopic Instrument}. \emph{The Astronomical Journal}, 164:\penalty0 207, 2022.
\doi{10.3847/1538-3881/ac882b}.

\bibitem[{DESI Collaboration} et~al.(2026){DESI Collaboration}, {Abdul Karim}, Adame,
et~al.]{desidr1}
{DESI Collaboration}, M.~{Abdul Karim}, A.~G. Adame, et~al. {Data Release 1 of the Dark Energy
Spectroscopic Instrument}. \emph{The Astronomical Journal}, 171:\penalty0 285, 2026.
\arxiv{2503.14745}.

\bibitem[Fitzpatrick et~al.(2014)Fitzpatrick, Olsen, Economou, et~al.]{fitzpatrick14}
M.~J. Fitzpatrick, K.~Olsen, F.~Economou, et~al. {The NOAO Data Laboratory: a conceptual
overview}. In \emph{Observatory Operations: Strategies, Processes, and Systems V}, volume 9149
of \emph{Proceedings of SPIE}, 91491T, 2014. \doi{10.1117/12.2057445}.

\bibitem[Greene and Ho(2007)]{gh07}
J.~E. Greene and L.~C. Ho. {A new sample of low-mass black holes in active galaxies}. \emph{The
Astrophysical Journal}, 670:\penalty0 92--104, 2007. \doi{10.1086/522082}.

\bibitem[Greene et~al.(2020)Greene, Strader, and Ho]{greene20}
J.~E. Greene, J.~Strader, and L.~C. Ho. {Intermediate-mass black holes}. \emph{Annual Review of
Astronomy and Astrophysics}, 58:\penalty0 257--312, 2020.
\doi{10.1146/annurev-astro-032620-021835}.

\bibitem[Guo et~al.(2026)Guo, Wu, Zuo, et~al.]{guo26}
H.~Guo, J.~Wu, W.~Zuo, et~al. {The Intermediate-Mass Black Hole Reverberation Mapping Project:
scientific overview and sample characteristics}. \arxiv{2609.02179}, 2026.

\bibitem[Harris et~al.(2020)Harris, Millman, van~der Walt, et~al.]{numpy}
C.~R. Harris, K.~J. Millman, S.~J. van~der Walt, et~al. {Array programming with NumPy}.
\emph{Nature}, 585:\penalty0 357--362, 2020. \doi{10.1038/s41586-020-2649-2}.

\bibitem[Hunter(2007)]{matplotlib}
J.~D. Hunter. {Matplotlib: a 2D graphics environment}. \emph{Computing in Science \&
Engineering}, 9:\penalty0 90--95, 2007. \doi{10.1109/MCSE.2007.55}.

\bibitem[Juneau et~al.(2024)Juneau, Jacques, Pothier, et~al.]{sparcl}
S.~Juneau, A.~Jacques, S.~Pothier, et~al. {SPARCL: SPectra Analysis and Retrievable Catalog
Lab}. \arxiv{2401.05576}, 2024.

\bibitem[Liu and Rong(2026)]{liurong}
S.~Liu and Y.~Rong. {A direct DESI--SDSS two-fibre test of aperture bias in optical
emission-line diagnostics}. \arxiv{2609.06493}, 2026.

\bibitem[McKinney(2010)]{pandas}
W.~McKinney. {Data structures for statistical computing in Python}. In S.~van~der Walt and
J.~Millman, editors, \emph{Proceedings of the 9th Python in Science Conference}, pages 56--61,
2010. \doi{10.25080/Majora-92bf1922-00a}.

\bibitem[Nikutta et~al.(2020)Nikutta, Fitzpatrick, Scott, and Weaver]{nikutta20}
R.~Nikutta, M.~Fitzpatrick, A.~Scott, and B.~A. Weaver. {Data Lab---a community science
platform}. \emph{Astronomy and Computing}, 33:\penalty0 100411, 2020.
\doi{10.1016/j.ascom.2020.100411}.

\bibitem[Pucha et~al.(2026)Pucha, Juneau, Mezcua, et~al.]{pucha26}
R.~Pucha, S.~Juneau, M.~Mezcua, et~al. {A new record census of dwarf AGN and a bimodal $M_{\rm
BH}$--$M_{\star}$ scaling relation with DESI DR1}. \emph{The Astrophysical Journal},
1009:\penalty0 150, 2026. \doi{10.3847/1538-4357/ae9859}.

\bibitem[Pucha and {The DESI Collaboration}(2026)]{puchadata}
R.~Pucha and {The DESI Collaboration}. {Supplementary data for `A new record census of dwarf AGN
and a bimodal MBH-M* scaling relation with DESI DR1'}. Zenodo, v2, 2026.
\doi{10.5281/zenodo.21539891}.

\bibitem[Reines et~al.(2013)Reines, Greene, and Geha]{reines13}
A.~E. Reines, J.~E. Greene, and M.~Geha. {Dwarf galaxies with optical signatures of active
massive black holes}. \emph{The Astrophysical Journal}, 775:\penalty0 116, 2013.
\doi{10.1088/0004-637X/775/2/116}.

\bibitem[Ricci and Trakhtenbrot(2023)]{ricci23}
C.~Ricci and B.~Trakhtenbrot. {Changing-look active galactic nuclei}. \emph{Nature Astronomy},
7:\penalty0 1282--1294, 2023. \doi{10.1038/s41550-023-02108-4}.

\bibitem[{Rodr{\'\i}guez Morales} et~al.(2026){Rodr{\'\i}guez Morales}, Mezcua, Pucha,
et~al.]{rodriguez26}
V.~{Rodr{\'\i}guez Morales}, M.~Mezcua, R.~Pucha, et~al. {The largest sample of AGN outflows in
dwarf galaxies using DESI DR1}. \arxiv{2607.02655}, 2026.

\bibitem[Siudek et~al.(2024)Siudek, Pucha, Mezcua, et~al.]{siudek24}
M.~Siudek, R.~Pucha, M.~Mezcua, et~al. {Value-added catalog of physical properties for more than
1.3 million galaxies from the DESI survey}. \emph{Astronomy \& Astrophysics}, 691:\penalty0
A308, 2024. \doi{10.1051/0004-6361/202451761}.

\bibitem[Vazdekis et~al.(2016)Vazdekis, Koleva, Ricciardelli, R{\"o}ck, and
Falc{\'o}n-Barroso]{emiles}
A.~Vazdekis, M.~Koleva, E.~Ricciardelli, B.~R{\"o}ck, and J.~Falc{\'o}n-Barroso. {UV-extended
E-MILES stellar population models: young components in massive early-type galaxies}.
\emph{Monthly Notices of the Royal Astronomical Society}, 463:\penalty0 3409--3436, 2016.
\doi{10.1093/mnras/stw2231}.

\bibitem[Virtanen et~al.(2020)Virtanen, Gommers, Oliphant, et~al.]{scipy}
P.~Virtanen, R.~Gommers, T.~E. Oliphant, et~al. {SciPy 1.0: fundamental algorithms for
scientific computing in Python}. \emph{Nature Methods}, 17:\penalty0 261--272, 2020.
\doi{10.1038/s41592-019-0686-2}.

\bibitem[York et~al.(2000)York, Adelman, {Anderson, Jr.}, et~al.]{york00}
D.~G. York, J.~Adelman, J.~E. {Anderson, Jr.}, et~al. {The Sloan Digital Sky Survey: technical
summary}. \emph{The Astronomical Journal}, 120:\penalty0 1579--1587, 2000. \doi{10.1086/301513}.

\end{thebibliography}
\end{document}